\documentclass[aps,prl,twocolumn,nofootinbib,amsmath,amssymb,longbibliography]{revtex4-2}

\usepackage{CJKutf8}
\usepackage{amsthm,mathtools,bm}
\usepackage{graphicx}
\graphicspath{{./}}
\usepackage{booktabs}
\usepackage{xcolor}
\usepackage[colorlinks=true,linkcolor=blue!60!black,citecolor=blue!60!black,urlcolor=blue!60!black]{hyperref}

\newtheorem{theorem}{Theorem}
\newtheorem{proposition}{Proposition}
\newtheorem{lemma}[theorem]{Lemma}

\theoremstyle{definition}

\newcommand{\Nsig}{\mathcal N_\sigma}
\newcommand{\Ic}{I_{\rm c}}

\begin{document}
\begin{CJK*}{UTF8}{bkai}

\title{Tighter bounds on the quantum capacity of the additive Gaussian noise channel}

\author{Mao Lin (林茂)}
\affiliation{AWS Quantum Technologies, Seattle, Washington 98170, USA}

\date{\today}

\begin{abstract}
The quantum capacity of the additive Gaussian noise channel $\mathcal{N}_\sigma$ is known to be positive for
$\sigma<1/\sqrt e$, where a thermal input suffices, and zero for $\sigma\ge1/\sqrt2$, where the channel is antidegradable,
and remains undetermined for intermediate $\sigma$. We improve both the lower and upper bounds in this work. We first show that
$1/\sqrt e$ is the threshold of every single-mode Gaussian input, so that a non-Gaussian input is necessary to surpass the
thermal-state lower bound. We then exhibit one such family of inputs, the three-component squeezed cat codes, and certify that their coherent information is positive up to $\sigma=0.6304>1/\sqrt e$, narrowing the undetermined interval to $0.6304<\sigma<1/\sqrt2$.
On the upper side, a degradable
extension of $\mathcal{N}_\sigma$ yields a closed-form bound on the quantum capacity, the best known for
$0.3639<\sigma<1/\sqrt2$, and we prove that no bound built from such a degradable extension can vanish before $1/\sqrt2$.

\end{abstract}

\maketitle
\end{CJK*}

\textit{Introduction.---}The additive Gaussian noise channel $\Nsig$, also known as the Gaussian random-displacement channel, displaces the
quadratures of a bosonic mode as $\hat x\mapsto\hat x+\xi_x$ and $\hat p\mapsto\hat p+\xi_p$, where $\xi_x$ and $\xi_p$ are independent
classical Gaussian variables with zero mean and variance $\sigma^2$. The quantum capacity of a channel $\mathcal N$, the largest rate at
which quantum information can be sent reliably per channel use, is its regularized coherent information
\cite{Lloyd1997,Shor2002,Devetak2005},
\begin{equation}
Q(\mathcal N)=\lim_{N\to\infty}\frac1N\sup_{\hat\rho}\,\Ic\big(\mathcal N^{\otimes N},\hat\rho\big),
\label{eq:Q}
\end{equation}
where $\Ic(\mathcal N,\hat\rho)\equiv S(\mathcal N(\hat\rho))-S(\mathcal N^{\rm c}(\hat\rho))$ is the coherent information,
$S(\hat\rho)\equiv-{\rm Tr}[\hat\rho\log_2\hat\rho]$, and $\mathcal N^{\rm c}$ is the complementary channel, which sends the input to the
environment. Evaluating Eq.~\eqref{eq:Q} is difficult because it requires a maximization over the inputs of arbitrarily many uses at once.

For $\Nsig$ the capacity is known only to lie in the range
\begin{align}
\big[-\log_2(e\sigma^2)\big]_+\ &\le\ Q(\Nsig)\ \le\ \min\big\{f_{\rm NAJ}(\sigma),\,f_{\rm FKG}(\sigma)\big\},\nonumber\\
f_{\rm NAJ}(\sigma)&=\Big[\log_2\tfrac{1-\sigma^2}{\sigma^2}\Big]_+,\nonumber\\
f_{\rm FKG}(\sigma)&=\Big[-\log_2(e\sigma^2)+2g\Big(\tfrac{\sqrt{1+\sigma^4}-1}{2}\Big)\Big]_+,
\label{eq:bracket}
\end{align}
where $[y]_+=\max\{y,0\}$ and $g(x)=(x+1)\log_2(x+1)-x\log_2x$. $f_{\rm NAJ}$ follows from a data-processing argument \cite{NohAlbertJiang2019,RosatiMariGiovannetti2018}, and $f_{\rm FKG}$ is the
flagged-extension bound of \cite{FanizzaKianvashGiovannetti2021}. The two upper bounds cross at $\sigma\approx0.6734$, above which 
$f_{\rm NAJ}$ is smaller than $f_{\rm FKG}$ and vanishes at $\sigma=1/\sqrt{2}$, the antidegradable point of $\Nsig$ \cite{LamiKhatriAdessoWilde2019}.
The lower bound, achieved by a thermal input, has been known since 1999 \cite{HolevoWerner2001}, and it remains open whether any input can surpass it. 
There have been various attempts to certify a positive capacity at $\sigma\gtrsim1/\sqrt e$, but none has
succeeded. 
For example, square Gottesman--Kitaev--Preskill (GKP) codes \cite{GKP2001} concatenated with quantum polar codes have been shown to achieve the thermal-state lower bound, so that their rate vanishes exactly at $1/\sqrt e$ \cite{Subramanian2025}. The same GKP codes concatenated with surface codes have a numerically determined threshold indistinguishable from $1/\sqrt e$ \cite{Fukui2017,LinNoh2024}. Writing $\sigma_*$ for the smallest noise at
which $Q(\Nsig)$ vanishes, all that is known is therefore $\sigma_*\in[1/\sqrt e,1/\sqrt2]$.

\textit{Results.---}In this paper we improve both bounds in Eq.~\eqref{eq:bracket}. On the lower side we first show that the thermal
state is optimal among all single-mode Gaussian inputs, so that any improvement must come from a non-Gaussian input. We then exhibit one family of such inputs, the three-component squeezed cat codes, and certify with interval arithmetic
\cite{Mele2026} that their coherent information is positive up to $\sigma=0.6304$. Hence $Q(\Nsig)>0$ for all $\sigma\le0.6304$, which improves the lower bound.
We provide numerical evidence and an analytical argument that the improvement can be partially attributed to the squeezing of the components.
For the upper side, we adapt the approach of Ref.~\cite{FanizzaKianvashGiovannetti2021} and consider a flagged extension of $\Nsig$. The extension is degradable and yields a closed-form bound on the capacity of $\Nsig$, which improves the previously known bounds for $0.3639<\sigma<1/\sqrt2$. We further show that no bound built from a degradable extension can vanish before $1/\sqrt2$.

\textit{Optimality of the thermal state among single-mode Gaussian states.---}
We start by showing that thermal states, in the infinite-energy limit, achieve the largest coherent information among
all single-mode Gaussian states. This is a natural corollary of Lemma~1 of \cite{Mele2026}. Indeed, $\Nsig$ can be written 
as a thermal attenuator followed by a quantum-limited amplifier, and the result for the attenuator carries over in the
limit of large thermal occupation. The details of the proof are in SM Sec.~\ref{sm:ceiling}. Hence $[-\log_2(e\sigma^2)]_+$
is the \emph{thermal-state lower bound} of $\Nsig$, and any single-mode input that surpasses it must be non-Gaussian and mixed, since a pure input has $S(\Nsig(\hat\rho))=S(\Nsig^{\rm c}(\hat\rho))$ and hence $\Ic=0$. We now present one such family of states.

\textit{Squeezed cat code.---}This is an example of the bosonic rotation codes introduced in Ref.~\cite{GrimsmoCombesBaragiola2020}. For an integer $m$, $\alpha>0$, $r\in\mathbb R$ and $0<p<1$, we consider
\begin{align}
|C_j\rangle&\propto\frac{1}{m}\sum_{k=0}^{m-1}e^{-\frac{2\pi ijk}{m}}\hat R\left(\frac{2\pi k}{m}\right)\hat D(\alpha)\hat S(r)|0\rangle,\quad j=0,1,\nonumber\\
\hat\rho&=p\,|C_0\rangle\langle C_0|+(1-p)\,|C_1\rangle\langle C_1| ,
\label{eq:sqcat}
\end{align}
where $\hat R(\theta)=e^{i\theta\hat a^\dagger\hat a}$, $\hat D(\alpha)=e^{\alpha(\hat a^\dagger-\hat a)}$ and
$\hat S(r)=e^{r(\hat a^2-\hat a^{\dagger2})/2}$. Each codeword $|C_j\rangle$ is a superposition of $m$ \emph{components}, the primitive $\hat D(\alpha)\hat S(r)|0\rangle$ rotated by $2\pi k/m$ in phase space, with relative phases $e^{-2\pi ijk/m}$. Since $\langle n|C_j\rangle\propto\psi_n\sum_{k}e^{2\pi ik(n-j)/m}$, with
$\psi_n=\langle n|\hat D(\alpha)\hat S(r)|0\rangle$, and the sum vanishes unless $n\equiv j\ ({\rm mod}\ m)$, the codeword
$|C_j\rangle$ occupies only the Fock levels $n\equiv j\ ({\rm mod}\ m)$. The two codewords are therefore orthogonal, and $\hat\rho$
has rank two with eigenvalues $p$ and $1-p$. 

For $m=1$, the two codewords coincide, so $\hat\rho$ is pure and $\Ic=0$. For $m=2$, we optimized $\alpha$, $r$ and $p$ at
$\sigma=1/\sqrt e$ and found no state with positive coherent information. For $m=3$ the code does surpass the thermal-state lower bound and a simple
example is
\begin{equation}
\alpha=\tfrac{17}{4},\qquad r=-1,\qquad p=\tfrac12 ,
\label{eq:simple}
\end{equation}
which, truncated to its first $240$ Fock levels, achieves
$\Ic\ge3.9039\times10^{-4}$ bits at $\sigma=\sqrt{0.368}\approx0.6066>1/\sqrt e$.
We follow Ref.~\cite{Mele2026} to certify the result, and the  details can be found in SM
Sec.~\ref{sm:sqcat_cert}.

\begin{figure}[!t]
\centering
\includegraphics[width=\linewidth]{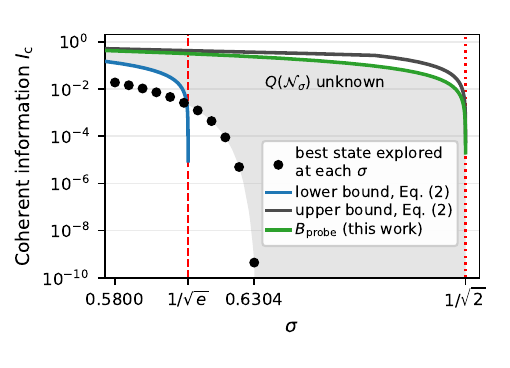}
\caption{Coherent information of the squeezed cat codes of Eq.~\eqref{eq:sqcat} with $m=3$ through $\Nsig$, in bits per channel
use. The black dots are the best state found at $\sigma=0.5800$ to $0.6250$ in steps of $0.005$ and at $\sigma=\sqrt{159/400}$. We also show the bounds of
Eq.~\eqref{eq:bracket} and our bound $B_{\rm probe}$ of Eq.~\eqref{eq:Brec} (green). Shaded: where $Q(\Nsig)$ is left unknown
by this work, between the best rate achieved and $B_{\rm probe}$. The region reaches the axis beyond $\sigma=0.6304$ and closes
at $1/\sqrt2$.}
\label{fig:lower}
\end{figure}

We further optimize the parameters $(\alpha,r,p)$ of the squeezed cat code with fixed $m=3$. The coherent information stays
positive up to $\sigma=\sqrt{159/400}>0.6304$, where the state with $\alpha=10.322$, $r=-1.326$ and $p=0.466$ has $\Ic\ge1.06\times10^{-10}$ bits. 
The black dots in Fig.~\ref{fig:lower} show, at each value of $\sigma$, the largest coherent information among the states we explored.
Every certified state is listed in SM
Sec.~\ref{sm:sqcat}. Since $\mathcal N_{\sigma'}=\mathcal N_{\sqrt{\sigma'^2-\sigma^2}}\circ\Nsig$ for $\sigma'>\sigma$, data
processing gives $Q(\mathcal N_{\sigma'})\le Q(\Nsig)$, and therefore $Q(\Nsig)>0$ for all $\sigma\le0.6304$.

\begin{figure}[!t]
\centering
\includegraphics[width=\linewidth]{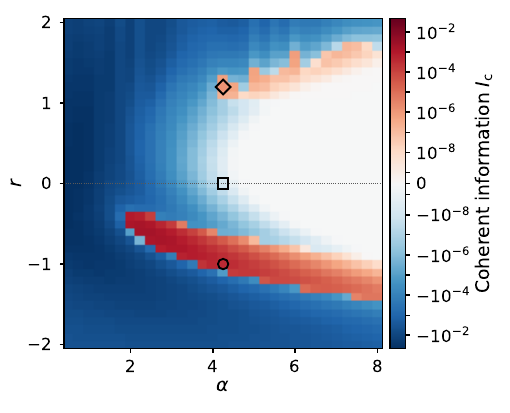}
\caption{Coherent information of the $m=3$ codes of Eq.~\eqref{eq:sqcat} with $p=1/2$ at $\sigma=1/\sqrt e$ over the
$(\alpha,r)$ plane, on a symmetric-logarithmic
color scale. The circle, square and diamond mark the three codes of Fig.~\ref{fig:wigner}, $\alpha=17/4$ with $r=-1$
[the state of Eq.~\eqref{eq:simple}], $r=0$ and $r=6/5$.}
\label{fig:m3map}
\end{figure}

\begin{figure}[!tb]
\centering
\includegraphics[width=\linewidth]{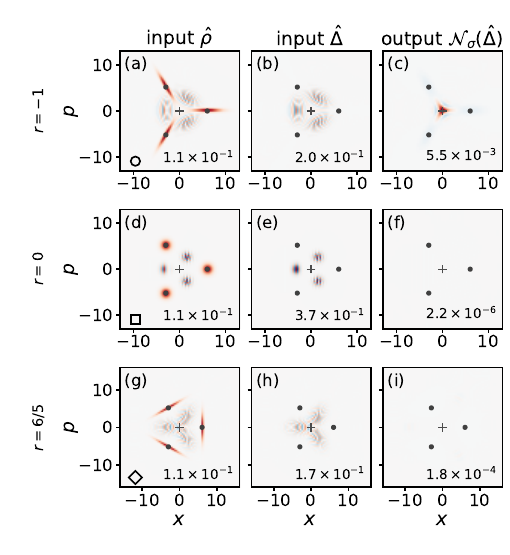}
\caption{Three $m=3$ codes of Eq.~\eqref{eq:sqcat} with $\alpha=17/4$ at $\sigma=1/\sqrt e$, $p=1/2$: the state of
Eq.~\eqref{eq:simple}, $r=-1$ (top), the cat code, $r=0$ (middle), and $r=6/5$ (bottom). Columns: the Wigner function $W$ of the
input $\hat\rho$, of the codeword difference $\hat\Delta=|C_0\rangle\langle C_0|-|C_1\rangle\langle C_1|$ at the input, and of its
output $\Nsig(\hat\Delta)$. Dots mark the component centers, at radius $\sqrt2\alpha$, and the cross marks the origin. The circle, square and diamond in
(a), (d) and (g) are the markers of the three codes in Fig.~\ref{fig:m3map}. Each column uses one color
scale for its three panels, set by the largest value in the column, and $\max|W|$ is given in each panel. On this common scale the
remnants in (i) and (f) are $30$ and $2500$ times smaller than that in (c) respectively.}
\label{fig:wigner}
\end{figure}

\textit{Remarks.---}Although we have certified that the $m=3$ squeezed cat code surpasses the thermal-state lower bound, the mechanism
responsible for it remains to be understood. In Fig.~\ref{fig:m3map} we show the coherent information of the $m=3$ codes with $p=1/2$ at
$\sigma=1/\sqrt e$ over the $(\alpha,r)$ plane, on a symmetric-logarithmic color scale. The data are obtained in double precision.
Positive values are confined to two bands with $r<0$ and $r>0$ where the components are elongated along and perpendicular to 
their displacements, respectively.
Along $r=0$ the coherent information is negative at every $\alpha$ in the scanned range, and it stays negative for the other values of $p$ we scanned, which indicates that squeezing of the components is needed to surpass the thermal-state lower bound.
To see the effect of squeezing explicitly, consider the difference
$\hat\Delta=|C_0\rangle\langle C_0|-|C_1\rangle\langle C_1|$ between the two codewords. Since the codewords differ only
through the interference between their components, $\hat\Delta$ consists of the coherences between pairs of components, and
$\Nsig(\hat\Delta)$, the difference of the two codeword outputs, quantifies the amount of coherence that survives the channel.
Figure~\ref{fig:wigner} shows the Wigner functions of $\hat\rho$, $\hat\Delta$ and $\Nsig(\hat\Delta)$ for the three codes marked in Fig.~\ref{fig:m3map}. 
The channel $\Nsig$ acts on the Wigner function as
\begin{equation*}
W(x,p)\mapsto\int\frac{d\xi_x\,d\xi_p}{2\pi\sigma^2}\,e^{-(\xi_x^2+\xi_p^2)/2\sigma^2}\,W(x-\xi_x,p-\xi_p).
% \label{eq:wigner_conv}
\end{equation*}
For the cat code $(r=0)$, the components are well separated and the channel erases the interference between them (Fig.~\ref{fig:wigner}(f)).
On the other hand, stretching the components along their displacements ($r<0$) extends them towards the origin, and there the coherence between
them survives the channel (Fig.~\ref{fig:wigner}(c)). Components stretched perpendicular to their displacements ($r=6/5$) keep a smaller remnant, at the three points where neighboring components approach (Fig.~\ref{fig:wigner}(i)).
This observation can be made quantitative. In SM Sec.~\ref{sm:sqcat_proof}, we show that for $p=1/2$ the coherent information of the
$m=3$ code satisfies, for all $\alpha$ and $r$,
\begin{equation}
\Ic\le\log_2\!\Big(1+4\,e^{-3\sigma^2\alpha^2/(1+2\sigma^2s)}\Big),\quad s=\tfrac{e^{2r}+3e^{-2r}}4,
\label{eq:sqcat_bound}
\end{equation}
where the exponential bounds the fraction of the coherence between two components that survives the channel, and $s$ is the
spread of a pair of components along the line joining them. At $\alpha=17/4$ and
$\sigma=1/\sqrt e$ the right-hand side is $6\times10^{-5}$ bits at $r=0$, indicating that the code cannot carry an appreciable coherent information at this value of $\alpha$ without squeezing. At $r=-1$ the bound rises to $0.11$ bits, consistent with the $3.9\times10^{-4}$ bits of coherent information that the state of Eq.~\eqref{eq:simple} attains.
The bound says nothing about the sign of the coherent information, however, since its right-hand side is positive everywhere, whereas
Fig.~\ref{fig:m3map} shows negative values in large parts of the $(\alpha,r)$ plane.
The mechanism that decides the sign of the coherent information of the squeezed cat codes therefore remains unknown.

\textit{A tighter upper bound from an environment record.---}We now turn to the upper bound on $Q(\Nsig)$. Recall that a Stinespring dilation
of $\Nsig$ is an isometry $\hat V\colon A\to BE$ that takes the input mode $A$ to the receiver's output $B$ and an environment $E$, such
that $\Nsig(\hat\rho)={\rm Tr}_E[\hat V\hat\rho\hat V^\dagger]$ and $\Nsig^{\rm c}(\hat\rho)={\rm Tr}_B[\hat V\hat\rho\hat V^\dagger]$.
An \emph{extension} of $\Nsig$ is a channel $\mathcal T\colon A\to BF$ that delivers a probe system $F$ together with $B$ and recovers $\Nsig$ when $F$ is discarded,
${\rm Tr}_F\circ\mathcal T=\Nsig$. Equivalently, $\mathcal T(\hat\rho)=({\rm id}_B\otimes\Lambda)(\hat V\hat\rho\hat V^\dagger)$ for some
channel $\Lambda\colon E\to F$, so the receiver is handed a processed part of the environment. 
Since $\Nsig={\rm Tr}_F\circ\mathcal T$, we have $Q(\Nsig)\le Q(\mathcal T)$ by data processing. The bound is computable when
$\mathcal T$ is \emph{degradable}, i.e.\ when the receiver can simulate the complementary channel of $\mathcal T$. Then the
capacity is single-letter, $Q(\mathcal T)=\sup_{\hat\rho}\Ic(\mathcal T,\hat\rho)$ \cite{DevetakShor2005}, and it is attained on Gaussian
inputs when $\mathcal T$ is Gaussian \cite{WolfPerezGarciaGiedke2007}. The bound $f_{\rm FKG}$ in Eq.~\eqref{eq:bracket} is obtained in
this way, with an $F$ that carries an estimate of the displacement that $\Nsig$ applied to the input.
The receiver can then partly undo the noise, so the extension stays strictly more capable than $\Nsig$. In particular, $f_{\rm FKG}(1/\sqrt2)=0.214$ bits 
at the antidegradability point of $\Nsig$, where its capacity is zero. How tight an extension bound can be is thus set by what $F$ reveals. 
Below we instead record an environment quadrature that reveals nothing about the input beyond what $B$ already knows.

We start with the dilation of $\Nsig$ used in Ref.~\cite{LinNoh2024}. Let ${\rm SUM}^{(\phi)}_{j\to k}:=\exp(-i\phi\,\hat x_j\hat p_k)$, which acts as
$\hat x_k\mapsto\hat x_k+\phi\,\hat x_j$ and $\hat p_j\mapsto\hat p_j-\phi\,\hat p_k$ and leaves the other quadratures untouched. Consider the three-mode state
\begin{align}
    \hat{\rho}\otimes|X\rangle\langle X|\otimes|P\rangle\langle P|,
\end{align}
where $\hat{\rho}$ is the state of the input mode A, and 
\begin{align}
    |X\rangle &=\int_{-\infty}^\infty d\xi_x\sqrt{P_\sigma(\xi_x)}|\hat{x}_2=\xi_x\rangle,\\
    |P\rangle &=\int_{-\infty}^\infty d\xi_p\sqrt{P_\sigma(\xi_p)}|\hat{p}_3=\xi_p\rangle
\end{align}
are two squeezed vacua of modes $2$ and $3$, the environment modes, with
$\langle\hat x_{2}^2\rangle=\langle\hat p_{3}^2\rangle=\sigma^2$ and $\langle\hat p_{2}^2\rangle=\langle\hat x_{3}^2\rangle=1/4\sigma^2$.
Here $P_\sigma(\xi)\equiv(2\pi\sigma^2)^{-1/2}\exp(-\xi^2/2\sigma^2)$ is the single-variable Gaussian function.
Then
\begin{align}
\Nsig(\hat\rho)&={\rm Tr}_{2,3}\big[\hat U\big(\hat\rho\otimes|X\rangle\langle X|\otimes|P\rangle\langle P|\big)\hat U^\dagger\big],\nonumber\\
\hat U&={\rm SUM}^{(-1)}_{1\to 3}\,{\rm SUM}^{(1)}_{2\to 1}.
\label{eq:dilation_main}
\end{align}
The proof of Eq.~\eqref{eq:dilation_main} can be found in \cite{LinNoh2024}.

Following the recipe above, we couple a fourth mode, the probe, to the environment modes before they are discarded. 
Consider the following extension
\begin{equation}
\mathcal T_\phi(\hat\rho):={\rm Tr}_{2,3}\big[\hat U_\phi\big(\hat\rho\otimes|X\rangle\langle X|\otimes|P\rangle\langle P|\otimes|0\rangle\langle0|\big)
\hat U_\phi^\dagger\big],
\label{eq:Tc_main}
\end{equation}
where $\hat U_\phi:={\rm SUM}^{(\phi)}_{3\to 4}\,\hat U$, and the added SUM gate acts only on modes $3$ and $4$. $\mathcal T_\phi$ is an extension of
$\Nsig$ because tracing out the fourth mode yields $\Nsig$. Under $\hat U_\phi$, the quadratures transform as
\begin{align}
\hat x_1&\mapsto\hat x_1'=\hat x_1+\hat x_2, & \hat p_1&\mapsto\hat p_1'=\hat p_1+\hat p_3,\nonumber\\
\hat x_2&\mapsto\hat x_2'=\hat x_2, & \hat p_2&\mapsto\hat p_2'=\hat p_2-\hat p_1,\nonumber\\
\hat x_3&\mapsto\hat x_3'=\hat x_3-\hat x_1', & \hat p_3&\mapsto\hat p_3'=\hat p_3-\phi\,\hat p_4,\nonumber\\
\hat x_4&\mapsto\hat x_4'=\hat x_4+\phi\,\hat x_3', & \hat p_4&\mapsto\hat p_4'=\hat p_4 .
\label{eq:record_main}
\end{align}
The probe thus records $\hat x_3'=\hat x_3-\hat x_1'$, a quantum-nondemolition
measurement whose back-action lands on $\hat p_3$.
We notice that the input enters $\hat x_4'$ only through $\hat x_1'$, which the receiver already holds, so the probe adds no information
about the input. The probe also carries a copy of $\hat x_3$, which is uncorrelated with $\hat x_2$ and $\hat p_3$, so it is uninformative
about the noise in the receiver's output as well. Furthermore, the probe perturbs the environment through $\hat p_3$, which allows us to make $\mathcal T_\phi$ degradable by tuning $\phi$.

We now determine $\phi$. From Eq.~\eqref{eq:Tc_main}, $\mathcal T_\phi$ and its complement $\mathcal T_\phi^{\rm c}$ are Gaussian channels, acting on the
covariance matrix of the input as $\mathbf V_{\hat\rho}\mapsto\mathbf X\mathbf V_{\hat\rho}\mathbf X^{\mathsf T}+\mathbf Y$ and
$\mathbf V_{\hat\rho}\mapsto\mathbf X^{\rm c}\mathbf V_{\hat\rho}\mathbf X^{{\rm c}\mathsf T}+\mathbf Y^{\rm c}$ respectively \cite{Weedbrook2012}. 
Since they both map one mode to two, $\mathbf X$, $\mathbf X^{\rm c}$ are $4\times2$ and $\mathbf Y$, $\mathbf Y^{\rm c}$ are $4\times4$ real matrices. 
$\mathcal T_\phi$ is degradable if there is a Gaussian channel $\mathcal G$ with real $4\times4$ matrices $(\mathbf X_{\mathcal G},\mathbf Y_{\mathcal G})$ obeying
\begin{align}
\mathbf X_{\mathcal G}\mathbf X&=\mathbf X^{\rm c},\qquad \mathbf X_{\mathcal G}\mathbf Y\mathbf X_{\mathcal G}^{\mathsf T}+\mathbf Y_{\mathcal G}=\mathbf Y^{\rm c},\nonumber\\
\mathbf Y_{\mathcal G}&+\tfrac i2\big(\mathbf\Omega-\mathbf X_{\mathcal G}\mathbf\Omega\mathbf X_{\mathcal G}^{\mathsf T}\big)\ge0 , \quad \mathbf\Omega=\big(\begin{smallmatrix}0&1\\-1&0\end{smallmatrix}\big)\otimes\mathbf I_2.
\label{eq:deg_cond_main}
\end{align}
The first two conditions express $\mathcal G\circ\mathcal T_\phi=\mathcal T_\phi^{\rm c}$ and fix eight of the $16$ entries of
$\mathbf X_{\mathcal G}$. The third condition, which requires $\mathcal G$ to be completely positive, admits a solution if and only if
\begin{equation}
\phi^2\ \ge\ \phi_c^2:=\frac{8\sigma^6}{1-4\sigma^4}.
\label{eq:cc_main}
\end{equation}
At $\phi=\phi_c$, $\mathcal G$ adds only a single squeezed vacuum as noise, the minimum compatible with complete positivity. 
A larger coupling keeps degradability but hands the receiver more and only raises the bound, hence $\phi_c$ yields the tightest bound from this construction (SM Sec.~\ref{sm:record}).

It remains to evaluate $\sup_{\hat\rho}\Ic(\mathcal T_{\phi_c},\hat\rho)$. Gaussian extremality for degradable Gaussian channels
restricts the supremum to Gaussian inputs \cite{WolfPerezGarciaGiedke2007}. Since a displacement of the input only displaces the output
\cite{Weedbrook2012} without affecting the coherent information, only the covariance matrix matters, and we write $\hat\rho_{\mathbf V}$ for
the zero-mean Gaussian state with covariance matrix $\mathbf V$. If $\mathbf C:=\mathbf V'-\mathbf V$ is positive definite,
$\hat\rho_{\mathbf V'}$ is a Gaussian mixture of displaced copies of $\hat\rho_{\mathbf V}$,
\begin{equation}
\hat\rho_{\mathbf V'}=\int\frac{d^2\alpha\;e^{-\alpha^{\mathsf T}\mathbf C^{-1}\alpha/2}}{2\pi\sqrt{\det\mathbf C}}\,
\hat D_\alpha\hat\rho_{\mathbf V}\hat D_\alpha^\dagger ,
\label{eq:mixture_main_alt}
\end{equation}
where $\alpha=(\alpha_x,\alpha_p)\in\mathbb R^2$ and $\hat D_\alpha=e^{i(\alpha_p\hat x-\alpha_x\hat p)}$ is the displacement operator
(SM Sec.~\ref{sm:record}). Since the coherent information of a degradable channel is concave \cite{YardHaydenDevetak2008},
$\Ic(\mathcal T_{\phi_c},\hat\rho_{\mathbf V'})\ge\Ic(\mathcal T_{\phi_c},\hat\rho_{\mathbf V})$. For a fixed $\mathbf V$, we can always find a $\lambda\mathbf I_2$ with sufficiently large $\lambda$ such that $\lambda\mathbf I_2-\mathbf V$ is positive definite, hence thermal inputs $\hat\tau_v:=\hat\rho_{v\mathbf I_2}$
suffice, and $\Ic(\mathcal T_{\phi_c},\hat\tau_v)$ is nondecreasing in $v$. Therefore
$\sup_{\hat\rho}\Ic(\mathcal T_{\phi_c},\hat\rho)=\lim_{v\to\infty}\Ic(\mathcal T_{\phi_c},\hat\tau_v)$.
Applying Eq.~\eqref{eq:record_main}, we have
\begin{equation}
\Ic(\mathcal T_{\phi_c},\hat\tau_v)=\sum_{s=\pm}\big[g(\nu^B_s-\tfrac12)-g(\nu^E_s-\tfrac12)\big],
\label{eq:Ic_thermal}
\end{equation}
where $\nu^B_\pm$ and $\nu_\pm^E$ are the symplectic eigenvalues of the receiver's and of the environment's output covariance matrices. More explicitly, we have 
\begin{align}
\nu^B_\pm&:=\tfrac12\big(\sqrt{A_+}\pm\sqrt{A_-}\big),\quad \nu^E_\pm:=\tfrac12\big(\sqrt{B_+}\pm\sqrt{B_-}\big),\nonumber\\
A_\pm&:=(u\pm\tfrac M2)^2+\tfrac12\phi_c^2u, \quad B_\pm:=\sigma^2(M\pm1)^2w+\sigma^4M^2
\label{eq:nu_thermal}
\end{align}
where $u:=v+\sigma^2$, $w:=v+1/4\sigma^2$ and
$M:=(1-4\sigma^4)^{-1/2}$.
As $v\to\infty$, we have 
\begin{align}
Q(\Nsig)\le Q(\mathcal T_{\phi_c})=B_{\rm probe}(\sigma):=g\big(\tfrac{M-1}{2}\big)-\log_2(e\sigma^2M)
\label{eq:Brec}
\end{align}
for $0<\sigma<1/\sqrt2$. The limit is approached from below with a gap of order $1/v$ (SM Sec.~\ref{sm:record}).

\begin{figure}[!t]
\centering
\includegraphics[width=\linewidth]{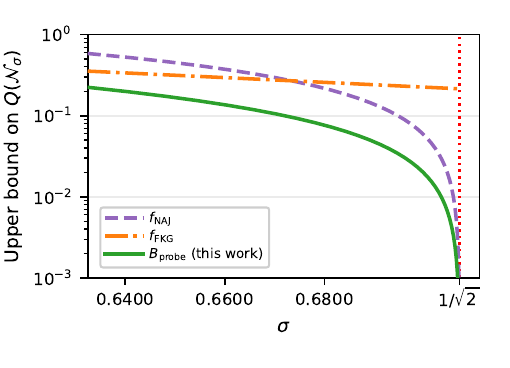}
\caption{Upper bounds on $Q(\Nsig)$ for the high-noise window $\sigma\in[0.6325,1/\sqrt2]$. The two published bounds 
\cite{NohAlbertJiang2019,FanizzaKianvashGiovannetti2021} cross at $\sigma\approx0.6734$, and the probe bound $B_{\rm probe}$ of
Eq.~\eqref{eq:Brec} is below both of them throughout the window shown. Like $f_{\rm NAJ}$, $B_{\rm probe}$ vanishes
at the antidegradability point $1/\sqrt2$, and no bound built from a
degradable extension can vanish earlier (see text and SM Sec.~\ref{sm:zeroset}). Below the window, for $\sigma<0.3639$, the ordering is
$f_{\rm FKG}<B_{\rm probe}<f_{\rm NAJ}$.
}
\label{fig:bounds}
\end{figure}

A direct comparison shows that $f_{\rm FKG}$ remains the better bound for $\sigma<0.3639$. For the high noise regime, on the other hand, $B_{\rm probe}$ lies below $f_{\rm NAJ}$ and $f_{\rm FKG}$ as shown in Fig.~\ref{fig:bounds}. At the antidegradability point $B_{\rm probe}$ vanishes together with $f_{\rm NAJ}$, with one third of its slope (SM Sec.~\ref{sm:record}). 
This is expected, since the probe is designed to reveal nothing about the input beyond what the receiver already holds, so $\mathcal T_{\phi_c}$ adds as little as possible to $\Nsig$, whereas the flags of Ref.~\cite{FanizzaKianvashGiovannetti2021} hand the receiver an estimate of the noise and keep $f_{\rm FKG}$ positive there.

\textit{Why the threshold cannot be lowered.---}It is natural to ask whether a better extension could lower the threshold of the upper
bound below $1/\sqrt2$. The answer is negative. For $\mathcal T_\phi$ this is visible since Eq.~\eqref{eq:cc_main} has no solution for $\sigma>1/\sqrt2$, and $B_{\rm probe}\to0$ by Eq.~\eqref{eq:Brec}. For a
general degradable extension $\mathcal T$ of $\Nsig$, $Q(\mathcal T)$ cannot vanish below the antidegradability point of $\Nsig$. This rests on two facts proved in SM Sec.~\ref{sm:zeroset}. First, a degradable channel $\mathcal T$ with $Q(\mathcal T)=0$ is antidegradable which follows from Petz's theorem \cite{Petz1986,Petz1988}. Second, if $\mathcal T$ is antidegradable, then so is $\mathcal M\circ\mathcal T$ for every completely positive trace-preserving map
$\mathcal M$ \cite{CubittRuskaiSmith2008}. Now suppose $Q(\mathcal T)=0$ at some $\sigma<1/\sqrt2$. Then
$\mathcal T$ is antidegradable, hence so is $\Nsig={\rm Tr}_F\circ\mathcal T$, contradicting the fact that $\Nsig$ is antidegradable if and
only if $\sigma\ge1/\sqrt2$ \cite{NohAlbertJiang2019,LamiKhatriAdessoWilde2019}. Lowering the threshold below $1/\sqrt2$ therefore requires
a different kind of argument, one that proves zero capacity for a channel that is not antidegradable.

\textit{Discussion.---}We have narrowed the window in which $Q(\Nsig)$ is undetermined to $0.6304<\sigma<1/\sqrt2$ and tightened
the upper bound. Several questions remain. On the upper side, the probe construction can be applied to other bosonic
channels to obtain better upper bounds, but a different approach is needed to lower the threshold below $1/\sqrt2$, since no bound built from
a degradable extension can vanish earlier. On the lower side, more understanding is needed. We do not know what decides the sign of
the coherent information of the squeezed cat codes, which is a small difference between the information reaching the receiver and the
environment, and the certified rates are tiny, $10^{-10}$ bits at the frontier. The symmetry analysis that recently explained how
symmetric codes raise the capacity threshold of the depolarizing channel \cite{Agarwal2026,Ahmed2026} may offer a route, and other instances of squeezed cat codes or bosonic rotation codes \cite{GrimsmoCombesBaragiola2020} may reach further.

\textit{Note added.---}While preparing this manuscript, we became aware of an updated version of Ref.~\cite{Mele2026}, whose results
overlap with ours. Its Corollary~S5 determines the optimal coherent information of $\Nsig$ over Gaussian inputs of any number of channel
uses, a statement that contains the single-mode Gaussian ceiling above. Its Sec.~V certifies positive coherent information for
non-Gaussian Fock-comb inputs at $\sigma=0.6083$ and $\sigma=0.6185$ (in its notation, $\xi=\sigma^2=0.37$ and $0.3825$), below the
frontier $\sigma=0.6304$ certified here, and reports numerically positive rates up to $\sigma\approx0.6403$. Its Proposition~S11 bounds
the quantum capacity of the thermal attenuator through a degradable extension that squeezes the complementary modes, a construction
related to the probe extension $\mathcal T_\phi$ used here.

\textit{AI statement.---}We used AI (Anthropic Claude Fable 5.1) to search for and optimize the non-Gaussian inputs, to explore
approaches, and to draft arguments. We independently verified every result reported here, and we take full responsibility for the
content of this paper.

\bibliographystyle{apsrev4-2}
\bibliography{nsigma_threshold}

\clearpage
\onecolumngrid
\begin{center}
{\large\bfseries Supplemental Material}\\[4pt]
{\large Tighter bounds on the quantum capacity of the additive Gaussian noise channel}
\end{center}
\vspace{6pt}
\twocolumngrid
\setcounter{theorem}{0}
\renewcommand{\thetheorem}{S\arabic{theorem}}
\setcounter{proposition}{0}
\renewcommand{\theproposition}{S\arabic{proposition}}
\setcounter{equation}{0}
\renewcommand{\theequation}{S\arabic{equation}}
\setcounter{table}{0}
\renewcommand{\thetable}{S\arabic{table}}
\setcounter{figure}{0}
\renewcommand{\thefigure}{S\arabic{figure}}
\setcounter{section}{0}
\renewcommand{\thesection}{S\arabic{section}}
\renewcommand{\thesubsection}{S\arabic{section}.\arabic{subsection}}
\makeatletter\renewcommand{\p@subsection}{}\makeatother
\newcommand{\smsection}[1]{\refstepcounter{section}\setcounter{subsection}{0}\section*{\thesection.\ #1}}
\newcommand{\smsubsection}[1]{\refstepcounter{subsection}\subsection*{\thesubsection\ #1}}

\noindent Conventions and notation for the whole Supplemental Material are collected in Sec.~\ref{sm:conventions}. This Supplemental
Material contains the proof of the single-mode Gaussian ceiling (Sec.~\ref{sm:ceiling}), the squeezed-cat codes of
Eq.~\eqref{eq:sqcat} with the states behind Fig.~\ref{fig:lower} and the certification procedure (Sec.~\ref{sm:sqcat}), the proof of
the probe bound of Eq.~\eqref{eq:Brec} (Sec.~\ref{sm:record}), and the relation between degradable extensions and antidegradability (Proposition~\ref{prop:zeroset},
Sec.~\ref{sm:zeroset}).

\smsection{Conventions}\label{sm:conventions}
Let $\hat x$, $\hat p$ denote the quadrature operators, with $[\hat x,\hat p]=i$. For $N$ modes we order the quadratures as
$\hat{\mathbf r}=(\hat x_1,\dots,\hat x_N,\hat p_1,\dots,\hat p_N)^{\mathsf T}$, so that $[\hat r_i,\hat r_j]=i\Omega_{ij}$ with
$\mathbf\Omega=\big(\begin{smallmatrix}0&1\\-1&0\end{smallmatrix}\big)\otimes\mathbf I_N$. The covariance matrix of a state is
$V_{ij}=\frac12\langle\{\hat r_i-\langle\hat r_i\rangle,\hat r_j-\langle\hat r_j\rangle\}\rangle$, so that the vacuum has
$\mathbf V=\frac12\mathbf I_2$, the thermal state $\hat\tau_n$ with mean photon number $n$ has $\mathbf V=(n+\frac12)\mathbf I_2$, and $\Nsig$
acts as $\mathbf V\mapsto\mathbf V+\sigma^2\mathbf I_2$. If $\pm\nu_k$ are the eigenvalues of $i\mathbf\Omega\mathbf V$, the entropy of a
Gaussian state is
\begin{align}
S(\hat\rho)&=\sum_k g\big(\nu_k-\tfrac12\big),\nonumber\\
g(n)&=(n+1)\log_2(n+1)-n\log_2n ,
\label{eq:g_sm}
\end{align}
so that $S(\hat\tau_n)=g(n)$. A one-mode Gaussian channel without displacement acts as
$\mathbf V\mapsto\mathbf X\mathbf V\mathbf X^{\mathsf T}+\mathbf Y$ and is determined by the pair $(\mathbf X,\mathbf Y)$
\cite{Weedbrook2012}. For the thermal attenuator $\Phi_{\eta,\nu}$, the quantum-limited amplifier $\mathcal A_G$ and $\Nsig$,
we have \cite{Noh2020thesis}
\begin{align}
\Phi_{\eta,\nu}:&\ \ \big(\sqrt\eta\,\mathbf I_2,\ (1-\eta)(\nu+\tfrac12)\mathbf I_2\big),\nonumber\\
\mathcal A_G:&\ \ \big(\sqrt G\,\mathbf I_2,\ \tfrac12(G-1)\mathbf I_2\big),\nonumber\\
\Nsig:&\ \ \big(\mathbf I_2,\ \sigma^2\mathbf I_2\big).
\label{eq:XY_sm}
\end{align}

\smsection{The single-mode Gaussian ceiling of $\Nsig$}\label{sm:ceiling}

Let $\mathsf G_1$ be the set of single-mode Gaussian states and let
$\hat\tau_n$ be the thermal state of mean photon number $n$. The main text asserts that for every $\sigma>0$
\begin{equation}
\sup_{\hat\rho\in\mathsf G_1}\Ic(\Nsig,\hat\rho)=\sup_{n\ge0}\Ic(\Nsig,\hat\tau_n)=\big[-\log_2(e\sigma^2)\big]_+ ,
\label{eq:ceiling_sm}
\end{equation}
so that no single-mode Gaussian input has positive coherent information once $\sigma\ge1/\sqrt e$. The second equality is the thermal
result of Holevo and Werner and Br\'adler. Holevo and Werner computed $\Ic(\Nsig,\hat\tau_n)$ and its limit $-\log_2(e\sigma^2)$ as $n\to\infty$
\cite{HolevoWerner2001}, and Br\'adler showed that within the thermal family the limit is the supremum whenever it is positive
\cite{Bradler2015}. The content of
Eq.~\eqref{eq:ceiling_sm} is that \emph{squeezing does not help}, which is not obvious, because the two entropies in $\Ic$ could respond
differently to squeezing. For the thermal attenuator this question was settled in \cite{Mele2026}, whose Lemma~1 states that for $0<\eta<1$ and $\nu\ge0$,
\begin{align}
\sup_{\hat\rho\in\mathsf G_1}\Ic(\Phi_{\eta,\nu},\hat\rho)&=\Big[\log_2\frac{\eta}{1-\eta}-g(\nu)\Big]_+.
\label{eq:mele_lemma}
\end{align}
Their statement does not cover $\Nsig$: the additive-noise channel belongs to a different class in Holevo's classification of one-mode
Gaussian channels, since it leaves the quadratures unchanged, $\mathbf X=\mathbf I_2$, whereas the attenuator contracts them,
$\mathbf X=\sqrt\eta\,\mathbf I_2$ (Sec.~\ref{sm:conventions}). We show here
that Eq.~\eqref{eq:ceiling_sm} nevertheless follows from Eq.~\eqref{eq:mele_lemma}. The idea is that $\Nsig$ is a
thermal attenuator followed by a quantum-limited amplifier, processing the output cannot increase the coherent information, and the
attenuator bound tends to $-\log_2(e\sigma^2)$ when the thermal occupation of the attenuator's environment is sent to infinity.

\begin{proof}[Proof of Eq.~\eqref{eq:ceiling_sm}]
Fix $\sigma>0$ and an auxiliary parameter $\nu\ge0$, and set
\begin{equation}
\eta=\frac{\nu+1}{\nu+1+\sigma^2},\qquad G=\frac1\eta=1+\frac{\sigma^2}{\nu+1},
\label{eq:eta_G}
\end{equation}
so that $1/(1+\sigma^2)\le\eta<1$ and $G>1$. We have $\Nsig=\mathcal A_G\circ\Phi_{\eta,\nu}$ because
\begin{align}
\mathbf V\ \mapsto\ &G\eta\,\mathbf V+\big[G(1-\eta)(\nu+\tfrac12)+\tfrac12(G-1)\big]\mathbf I_2\nonumber\\
&=\mathbf V+\sigma^2\,\mathbf I_2.
\end{align}
Since $\mathcal A_G$ acts on the channel output of $\Phi_{\eta,\nu}$, the data-processing inequality for the coherent information
\cite{SchumacherNielsen1996} gives, for every $\hat\rho\in\mathsf G_1$,
\begin{align}
\Ic(\Nsig,\hat\rho)\ \le\ \Ic(\Phi_{\eta,\nu},\hat\rho).
\label{eq:dpi}
\end{align}
Combining Eq.~\eqref{eq:mele_lemma} and Eq.~\eqref{eq:dpi} yields
\begin{equation}
\Ic(\Nsig,\hat\rho)\ \le\ \Ic(\Phi_{\eta,\nu},\hat\rho)\ \le\ \Big[-\log_2\sigma^2-\nu\log_2\Big(1+\frac1\nu\Big)\Big]_+ .
\label{eq:nu_bound}
\end{equation}
The left-hand side of Eq.~\eqref{eq:nu_bound} does not depend on $\nu$, and the function $\nu\mapsto\nu\ln(1+1/\nu)$ is increasing
for $\nu\in(0,\infty)$. Since $\nu\log_2(1+1/\nu)\to\log_2e$ as $\nu\to\infty$, taking $\nu\to\infty$ gives
\begin{equation}
\Ic(\Nsig,\hat\rho)\ \le\ \big[-\log_2(e\sigma^2)\big]_+\qquad\text{for every }\hat\rho\in\mathsf G_1 .
\end{equation}
Furthermore, the vacuum $\hat\tau_0$ is pure, so $\Ic(\Nsig,\hat\tau_0)=0$, and $\Ic(\Nsig,\hat\tau_n)\to-\log_2(e\sigma^2)$ as
$n\to\infty$ \cite{HolevoWerner2001}. Since thermal states are Gaussian, Eq.~\eqref{eq:ceiling_sm} follows from
\begin{align*}
\big[-\log_2(e\sigma^2)\big]_+\ &\le\ \sup_{n\ge0}\Ic(\Nsig,\hat\tau_n)\\
&\le\ \sup_{\hat\rho\in\mathsf G_1}\Ic(\Nsig,\hat\rho)\ \le\ \big[-\log_2(e\sigma^2)\big]_+ .\qedhere
\end{align*}
\end{proof}

\smsection{The squeezed cat codes}\label{sm:sqcat}
\providecommand{\flagket}{|\mathord{\perp}\rangle}
\providecommand{\flagproj}{|\mathord{\perp}\rangle\langle\mathord{\perp}|}

In this section, we provide more details on certifying that the squeezed cat codes surpass the thermal-state lower bound, and a proof of Eq.~\eqref{eq:sqcat_bound}. The certification procedure follows mostly that in Ref.~\cite{Mele2026}.

\smsubsection{Evaluation of the coherent information}\label{sm:sqcat_eval}
Let $\hat\rho$ be a code of Eq.~\eqref{eq:sqcat} with parameters $(\alpha,r,p)$, truncated to its first $L$ Fock levels and
renormalized, with $L$ chosen such that the population of the untruncated state beyond these levels is below $10^{-15}$. As in
Ref.~\cite{Mele2026}, this finite-support state is the object whose coherent information is evaluated and certified. The purification of the state reads
\begin{align}
|\Psi\rangle_{RA}&=\sqrt p\,|0\rangle_R|C_0\rangle+\sqrt{1-p}\,|1\rangle_R|C_1\rangle\nonumber\\
&=Z^{-1/2}\sum_{j=0,1}\sum_{n<L}P_{jn}\,|j\rangle_R|n\rangle_A,
\label{eq:sm_state_c}
\end{align}
where $P_{jn}$ are the amplitudes stored in double precision and $Z=\sum_{j,n}P_{jn}^2$.

Let $\hat P_D=\sum_{n<D}|n\rangle\langle n|$ and let $\flagket$ be a state orthogonal to the retained Fock space. The cutoff-erasure channel is defined as
\begin{align}
\mathcal T_D(\hat X)&:=\hat P_D\hat X\hat P_D+\epsilon(\hat X)\,\flagproj,\nonumber\\
\epsilon(\hat X)&:={\rm Tr}(\hat X)-{\rm Tr}(\hat P_D\hat X\hat P_D).
\label{eq:sm_cutoff}
\end{align}
The channel $\mathcal T_D$ is completely positive and trace preserving, and it keeps the Fock levels
below $D$ and records in the flag $\flagket$ that the cutoff was exceeded. By the data-processing inequality,
\begin{align}
\Ic(\Nsig,\hat\rho)\ &\ge\ \Ic(\mathcal T_D\circ\Nsig,\hat\rho)\nonumber\\
&=S\big(\mathcal T_D(\hat\rho_B)\big)-S\big(({\rm id}_R\otimes\mathcal T_D)(\hat\rho_{RB})\big),
\label{eq:sm_dpi}
\end{align}
where $\hat\rho_B=\Nsig(\hat\rho)$ and $\hat\rho_{RB}=({\rm id}_R\otimes\Nsig)(|\Psi\rangle\langle\Psi|)$ are the output and the
joint output of the channel. The right-hand side involves only the $(D+1)$-dimensional output (the levels $0,\dots,D-1$ and the flag)
and the input, which is supported on $L$ Fock levels.

Recall $\Nsig=\mathcal A_G\circ\mathcal L_\eta$, where $\mathcal L_\eta=\Phi_{\eta,0}$ is the pure-loss channel, with $\eta=1/(1+\sigma^2)$ and $G=1+\sigma^2$, so that $1-\eta=(G-1)/G=\sigma^2/(1+\sigma^2)\equiv t$. In the Fock basis
\cite{IvanSabapathySimon2011}
\begin{align}
\hat L_\ell&=\sum_{n\ge\ell}\sqrt{\binom n\ell t^{\ell}(1-t)^{n-\ell}}\;|n-\ell\rangle\langle n|,\nonumber\\
\hat A_k&=\sum_{n\ge0}\sqrt{\binom{n+k}k(1-t)^{n+1}t^{k}}\;|n+k\rangle\langle n|,
\label{eq:sm_kraus_c}
\end{align}
and $\Nsig(\hat X)=\sum_{k,\ell\ge0}\hat A_k\hat L_\ell\hat X\hat L_\ell^\dagger\hat A_k^\dagger$. Because the input in
Eq.~\eqref{eq:sm_state_c} has finite support and the cutoff makes the output finite dimensional, every matrix element of
$\mathcal T_D(\hat\rho_B)$ and $({\rm id}_R\otimes\mathcal T_D)(\hat\rho_{RB})$ is a finite sum. At rational $\sigma^2$, and hence
rational $t$, each term of these sums is a product of rational numbers and square roots of rational numbers, which can be enclosed to
any precision.

\begin{figure}[t]
\centering
\includegraphics[width=\linewidth]{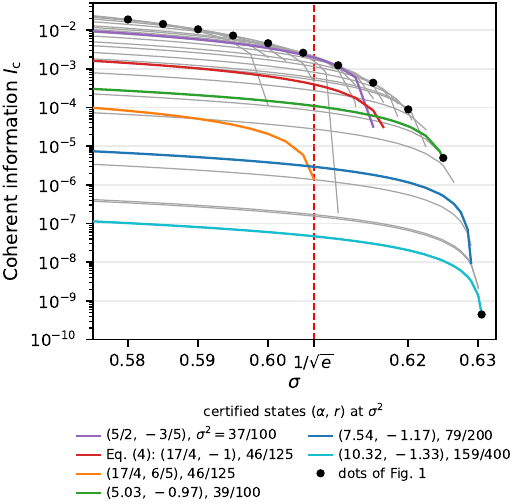}
\caption{Coherent information $\Ic(\sigma)$ of the codes behind the dots of Fig.~\ref{fig:lower} (gray, one code optimized at each of the
$11$ values of $\sigma$ of the dots of Fig.~\ref{fig:lower}) and of the certified states of Table~\ref{tab:sqcat_states} (color, labeled by
$(\alpha,r)$ and by the $\sigma^2$ of the certificate). The black dots are the values shown in Fig.~\ref{fig:lower}. Curves are drawn
where $\Ic>0$. All curves and dots are double-precision values. The only certified values are those of Table~\ref{tab:sqcat_states}, one
point on each colored curve.}
\label{fig:envelope}
\end{figure}

Take the state of Eq.~\eqref{eq:simple} at $\sigma^2=46/125$, where $t=46/171$, $L=240$ and $D=390$. A direct double-precision
calculation gives $S(\mathcal T_D(\hat\rho_B))\simeq3.4007785$, $S(({\rm id}_R\otimes\mathcal T_D)(\hat\rho_{RB}))\simeq3.4003881$ and
hence $\Ic\simeq3.904\times10^{-4}$ bits. This identifies a positive gap, but a floating-point calculation alone does not constitute a
proof, as the two entropies are a few bits each and their difference is $10^{-4}$. The double-precision values shown in
Figs.~\ref{fig:lower}, \ref{fig:m3map} and \ref{fig:envelope} are computed in a similar way. In the next subsection we follow
Appendix~A of Ref.~\cite{Mele2026} to certify the coherent information of the state.

\smsubsection{Certification of the coherent information}\label{sm:sqcat_cert}
We enclose every quantity entering Eq.~\eqref{eq:sm_dpi} in a certified interval, following Appendix~A of Ref.~\cite{Mele2026} in all
but one step, the enclosure of the eigenvalues, which we discuss separately below. Write $S(\hat X)=-{\rm Tr}\,\hat X\log_2\hat X$ for
positive $\hat X$ and $h(x)=-x\log_2x$.

\textit{Interval matrices.} For the output, Eq.~\eqref{eq:sm_cutoff} gives
$\mathcal T_D(\hat\rho_B)=\hat P_D\hat\rho_B\hat P_D\oplus\epsilon(\hat\rho_B)\,\flagproj$ with
$\epsilon(\hat\rho_B)=1-{\rm Tr}(\hat P_D\hat\rho_B\hat P_D)$, since ${\rm Tr}\,\hat\rho_B=1$. For $\hat\rho_{RB}$, the flag weight of
Eq.~\eqref{eq:sm_cutoff} becomes an operator on the reference,
\begin{align}
({\rm id}_R\otimes\mathcal T_D)(\hat\rho_{RB})&=(\hat 1_2\otimes \hat P_D)\hat\rho_{RB}(\hat 1_2\otimes \hat P_D)\nonumber\\
&\oplus\hat F\otimes\flagproj,
\label{eq:sm_blocks}
\end{align}
where $\hat 1_2$ is the identity operator on the two-dimensional reference and
\begin{equation}
\hat F=\hat\rho_R-{\rm Tr}_B[(\hat 1_2\otimes \hat P_D)\hat\rho_{RB}(\hat 1_2\otimes \hat P_D)],
\label{eq:sm_F}
\end{equation}
with $\hat\rho_R={\rm Tr}_A|\Psi\rangle\langle\Psi|$. Note that ${\rm Tr}\,\hat F=\epsilon(\hat\rho_B)$.
Since the entropy of a block-diagonal operator is the sum over the blocks, the two entropies in Eq.~\eqref{eq:sm_dpi} read
\begin{align}
S\big(\mathcal T_D(\hat\rho_B)\big)&=S_{B}+h\big(\epsilon(\hat\rho_B)\big),\nonumber\\
S\big(({\rm id}_R\otimes\mathcal T_D)(\hat\rho_{RB})\big)&=S_{RB}+S(\hat F),\nonumber\\
S_{B} &:=S(\hat P_D\hat\rho_B\hat P_D),\label{eq:sm_flag}\\
S_{RB} &:=S\big((\hat 1_2\otimes \hat P_D)\hat\rho_{RB}(\hat 1_2\otimes \hat P_D)\big)\nonumber.
\end{align}

The two retained blocks $\hat P_D\hat\rho_B\hat P_D$ and $(\hat 1_2\otimes \hat P_D)\hat\rho_{RB}(\hat 1_2\otimes \hat P_D)$ are 
$D\times D$ and $2D\times2D$ matrices, respectively, and every entry of them is evaluated in outward-rounded interval arithmetic with a
precision of $200$ bits, about $60$ decimal digits \cite{mpmath}. In particular, the rational parts are accumulated exactly, the square roots are enclosed, and every operation rounds
the lower endpoint down and the upper endpoint up, so that intervals can widen but never exclude the exact value. This gives interval matrices $[\hat P_D\hat\rho_B\hat P_D]$ and $[(\hat 1_2\otimes \hat P_D)\hat\rho_{RB}(\hat 1_2\otimes \hat P_D)]$ that
contain the retained blocks entrywise. The flag terms follow from them. The trace of $[\hat P_D\hat\rho_B\hat P_D]$ gives an interval for
$\epsilon(\hat\rho_B)$ and $h(\epsilon(\hat\rho_B))$. Since $\hat\rho_R={\rm Tr}_A|\Psi\rangle\langle\Psi|$
is known exactly, its entries $(\hat\rho_R)_{jk}=\sum_nP_{jn}P_{kn}/Z$ being rational numbers, the partial trace of
$[(\hat 1_2\otimes \hat P_D)\hat\rho_{RB}(\hat 1_2\otimes \hat P_D)]$ gives $\hat F$ through Eq.~\eqref{eq:sm_F} as a $2\times2$ interval
matrix. The two eigenvalues of $\hat F$ are enclosed in closed form, and the range of $h$ over each encloses $S(\hat F)$. We now
describe how to enclose the entropies of the two retained blocks.

\textit{Eigenvalue enclosures.}
Let $A$ be either retained block and $[A]$ its interval matrix. The entropy of $A$ requires its eigenvalues, which are only known
through $[A]$ and we enclose each of them in an interval in four steps.
(i)~Form the midpoint matrix $A_0$ of $[A]$, $(A_0)_{ij}=\frac12(\underline{A}_{ij}+\overline{A}_{ij})$ for $[A]_{ij}=[\underline{A}_{ij},\overline{A}_{ij}]$,
rounded to double precision, and compute its eigendecomposition in double precision. The resulting matrix of eigenvectors $U$ is only
approximately orthogonal and is used only to construct, in the next step, an exactly orthogonal matrix close to it (a poor $U$ would merely widen the enclosures below).
(ii)~Factorize $U$ by Householder reflections, $U=H(v_1)\cdots H(v_n)\,\Theta$ with $\Theta$ upper triangular, where
$H(v)=\hat 1-2vv^{\mathsf T}/v^{\mathsf T}v$ is the reflection along the vector $v$. This is computed in double precision, so the
factorization is only approximate and $\Theta\approx\pm\hat1$. The rounding errors of this step do not matter for what follows, because
$H(v)^{\mathsf T}H(v)=\hat1$ for \emph{any} real vector $v$, however it was obtained. Hence
\begin{equation}
Q=H(v_1)H(v_2)\cdots H(v_n),
\label{eq:sm_Q}
\end{equation}
with the vectors $v_k$ as computed, is exactly orthogonal, and $C=Q^{\mathsf T}AQ$ has exactly the eigenvalues of $A$. Since
$Q=U\Theta^{-1}$ with $\Theta\approx\pm\hat1$, $Q$ equals $U$ up to the signs of its columns and rounding errors, so $C$ is nearly diagonal.
Unlike Ref.~\cite{Mele2026}, we do not compute the entries of $Q$ exactly, because they would have tens of thousands of digits for our matrices. 
Instead we apply the reflections one after another to the identity matrix in interval arithmetic, with the computed $v_k$ as inputs, which gives an interval matrix $[Q]$ that contains $Q$ entrywise.
The widths of the entries of $[Q]$ grow roughly geometrically with the number of reflections applied, by a factor of about $1.5$ per
reflection on average, so this is done with a precision of $600$ bits (about $180$ decimal digits) for the smaller matrices and of up to
about $1400$ bits for the largest, which keeps the widths below $10^{-35}$ for all matrices of this paper. The single product
$[C]=[Q]^{\mathsf T}[A][Q]$, evaluated in interval arithmetic with $200$-bit precision, then contains $C$ entrywise.
(iii)~Gershgorin's circle theorem \cite{HornJohnson2013} locates the eigenvalues of $C$. For a real symmetric matrix with entries
$C_{ij}$, let $R_i=\sum_{j\ne i}|C_{ij}|$ be the sum of the moduli of the off-diagonal entries of row $i$ and
$I_i=[C_{ii}-R_i,\,C_{ii}+R_i]$. The theorem states that every eigenvalue of $C$ lies in $\bigcup_iI_i$, and that if the union of $k$ of the intervals
is disjoint from the union of the remaining $n-k$, then it contains exactly $k$ eigenvalues of $C$, when the eigenvalues are counted
with their multiplicities. We know $C$ only through $[C]$, so we enlarge the
intervals. For each row $i$ define
\begin{equation}
\Gamma_i=\big[\underline{C}_{ii}-r_i,\ \overline{C}_{ii}+r_i\big],\qquad r_i=\sum_{j\ne i}\sup|[C]_{ij}|,
\label{eq:sm_disc}
\end{equation}
with $\sup|[C]_{ij}|$ the largest modulus in the interval $[C]_{ij}$. Since $C_{ii}\in[C]_{ii}$ and $|C_{ij}|\le\sup|[C]_{ij}|$,
$\Gamma_i\supseteq I_i$. Both statements of the theorem therefore hold with $I_i$ replaced by $\Gamma_i$. The first is immediate. For
the second, suppose that the union of $k$ of the $\Gamma_i$ is disjoint from the union of the other $n-k$. The corresponding intervals
$I_i$, being subsets, are disjoint in the same way, so the theorem places exactly $k$ eigenvalues in their union, which lies inside
the union of the $k$ intervals $\Gamma_i$, and the other $n-k$ eigenvalues in the union of the remaining $I_j$, which lies inside the
union of the other $\Gamma_j$ and hence outside the union of the $k$ intervals $\Gamma_i$.
We therefore sort the $\Gamma_i$ and merge any two that overlap, which partitions them into groups
$G_1,\dots,G_m$ whose unions are disjoint intervals. A group of $k$ intervals contains exactly $k$ eigenvalues, each of which we enclose
in the group's union intersected with $[0,1]$,
\begin{equation}
\lambda\in\Big[\min_{i\in G}\big(\underline{C}_{ii}-r_i\big),\ \max_{i\in G}\big(\overline{C}_{ii}+r_i\big)\Big]\cap[0,1],
\label{eq:sm_eig_c}
\end{equation}
the intersection with $[0,1]$ because $A$ is positive with trace at most one. 
Groups of a single interval enclose one eigenvalue each, which is the case in Ref.~\cite{Mele2026}, where all intervals
are pairwise disjoint. Our matrices have hundreds of eigenvalues below $10^{-15}$, the size of the radii $r_i$, so their intervals overlap
and form one large group. We do not resolve the eigenvalues of such a group individually: all of them are enclosed in the single interval
\eqref{eq:sm_eig_c} of the group, and their contribution to the entropy is enclosed as their number times the range of $h$ over that
interval.
(iv)~As a consistency check, the sum of all the enclosures must contain the trace of $[A]$.

\textit{Entropy enclosures.} Since $h$ increases on $[0,e^{-1}]$ and decreases on $[e^{-1},1]$, its range over each interval
\eqref{eq:sm_eig_c} is determined by the endpoints and, if the interval contains $e^{-1}$, by $h(e^{-1})$. In particular an eigenvalue
enclosed in $[0,u]$ contributes $[0,h(u)]$. Summing the ranges in interval arithmetic, and adding the enclosures of
$h(\epsilon(\hat\rho_B))$ and $S(\hat F)$ as in Eq.~\eqref{eq:sm_flag}, gives enclosures $[S_B^-,S_B^+]$ and $[S_{RB}^-,S_{RB}^+]$ of the two entropies in
Eq.~\eqref{eq:sm_dpi}, and hence the two-sided enclosure
\begin{equation}
\Ic(\mathcal T_D\circ\Nsig,\hat\rho)\in\big[S_B^--S_{RB}^+,\ S_B^+-S_{RB}^-\big],
\label{eq:sm_bound}
\end{equation}
whose lower end is, by Eq.~\eqref{eq:sm_dpi}, a certified lower bound on $\Ic(\Nsig,\hat\rho)$.

\textit{Results.} Following this procedure for the state of Eq.~\eqref{eq:simple} at $\sigma^2=46/125$,
with $L=240$ and $D=390$, we obtain
\begin{align}
\Ic(\mathcal T_D\circ\Nsig,\hat\rho)&\in[3.90399122,\,3.90399203]\times10^{-4}\ \text{bits},\nonumber\\
\Ic(\Nsig,\hat\rho)&\ge3.90399122\times10^{-4}\ \text{bits},
\label{eq:sm_result}
\end{align}
the value quoted in the main text.
Table~\ref{tab:sqcat_states} lists all the certified states in this paper, including the state of Eq.~\eqref{eq:simple}, which is
the $r<0$ marker of Fig.~\ref{fig:m3map}, and the $r>0$ marker of Fig.~\ref{fig:m3map}, both at $\sigma^2=46/125$, a round-number example at $37/100$, and the states at
$39/100$, $79/200$ and $159/400$, each found by maximizing $\Ic$ over $(\alpha,r,p)$ at its $\sigma^2$.
The code that produces the data and figures of this paper is available in Ref.~\cite{codes_repo}.

\begin{table}[t]
\centering
\scriptsize
\caption{The certified squeezed cat codes, all with $m=3$. $\sigma^2$ is exact. $\alpha$, $r$, $p$ are the
parameters of Eq.~\eqref{eq:sqcat}, $L$ the number of stored Fock levels and $D$ the cutoff of
Eq.~\eqref{eq:sm_cutoff}. The last column gives the certified enclosure of $\Ic(\mathcal T_D\circ\Nsig,\hat\rho)$ in bits,
Eq.~\eqref{eq:sm_bound} rounded outward, whose lower end is a lower bound on $\Ic(\Nsig,\hat\rho)$. The first row is the state of
Eq.~\eqref{eq:simple}.}
\label{tab:sqcat_states}
\setlength{\tabcolsep}{2pt}
\renewcommand{\arraystretch}{1.25}
\begin{tabular}{llllrrl}
\hline\hline
$\sigma^2$ & $\alpha$ & $r$ & $p$ & $L$ & $D$ & $\Ic(\mathcal T_D\circ\Nsig,\hat\rho)$ (certified)\\
\hline
$\frac{46}{125}$ & $17/4$ & $-1$ & $1/2$ & 240 & 390 & $[3.90399122,\,3.90399203]\times10^{-4}$ \\
$\frac{46}{125}$ & $17/4$ & $6/5$ & $1/2$ & 200 & 350 & $[1.15612896,\,1.15620822]\times10^{-6}$ \\
$\frac{37}{100}$ & $5/2$ & $-3/5$ & $1/2$ & 150 & 280 & $[1.54090020,\,1.54090025]\times10^{-3}$ \\
$\frac{39}{100}$ & 5.027 & $-0.972$ & 0.448 & 260 & 400 & $[7.36774489,\,7.36783261]\times10^{-6}$ \\
$\frac{79}{200}$ & 7.537 & $-1.171$ & 0.459 & 440 & 600 & $[7.01468664,\,7.03365963]\times10^{-8}$ \\
$\frac{159}{400}$ & 10.322 & $-1.326$ & 0.466 & 660 & 840 & $[1.06019629,\,5.32634110]\times10^{-10}$ \\
\hline\hline
\end{tabular}
\end{table}

In Fig.~\ref{fig:lower} of the main text, the black dots are the best code found at each noise level, not one code evaluated at several noise levels.
Figure~\ref{fig:envelope} shows the coherent information of each of these codes as a function of $\sigma$. These codes, and all curves of
Fig.~\ref{fig:envelope}, are double-precision evaluations. The only certified values are those of Table~\ref{tab:sqcat_states}, one point
on each colored curve of Fig.~\ref{fig:envelope}. The last dot of Fig.~\ref{fig:lower}, at $\sigma=\sqrt{159/400}$, is the certified
point of the last row of the table.

\smsubsection{Proof of Eq.~\eqref{eq:sqcat_bound}}\label{sm:sqcat_proof}
In this section, we prove Eq.~\eqref{eq:sqcat_bound} for $m=3$. We focus on $p=1/2$, so that $\hat\rho=\frac12(|C_0\rangle\langle C_0|+|C_1\rangle\langle C_1|)$,
$\hat\Delta=|C_0\rangle\langle C_0|-|C_1\rangle\langle C_1|$, hence $|C_j\rangle\langle C_j|=\hat\rho+(-1)^j\frac12\hat\Delta$, and the two
codeword outputs are $\hat\sigma_j=\Nsig(|C_j\rangle\langle C_j|)=\Nsig(\hat\rho)+(-1)^j\frac12\Nsig(\hat\Delta)$. We write $\Nsig^{\rm c}$ for the complementary channel, $V$ for a Stinespring isometry with $\Nsig(\hat X)={\rm Tr}_E[V\hat XV^\dagger]$ and $\Nsig^{\rm c}(\hat X)={\rm Tr}_B[V\hat XV^\dagger]$. We also write $|\hat X|=\sqrt{\hat X^\dagger\hat X}$
and $\|\hat X\|_1={\rm Tr}|\hat X|$ for the absolute value and the trace norm of an operator $\hat X$,
$\|\hat X\|_\infty=\sup\{\|\hat Xv\|:\|v\|=1\}$ for its operator norm (equivalently, its largest singular value). The fidelity of two states is
$\mathcal F(\hat\rho,\hat\tau):=\|\sqrt{\hat\rho}\sqrt{\hat\tau}\|_1$,
which equals $|\langle\psi|\phi\rangle|$ for pure states. 
The proof relies on several lemmas.
\begin{lemma}\label{lem:sm_holevo}
For pure codewords $|C_j\rangle$, $\Ic=\chi_B-\chi_E$ where $\chi_{B,E}$ are Holevo informations defined as
\begin{align}
\chi_B&=S(\Nsig(\hat\rho))-\sum_jp_jS(\hat\sigma_j),\nonumber\\
\chi_E&=S(\Nsig^{\rm c}(\hat\rho))-\sum_jp_jS(\Nsig^{\rm c}(|C_j\rangle\langle C_j|)).
\label{eq:sm_holevo}
\end{align}
Both $\chi_{B,E}$ are nonnegative, so that
$\Ic\le\chi_B$.
\end{lemma}
\begin{proof}
$V|C_j\rangle$ is pure, so its two marginals $\hat\sigma_j$ and $\Nsig^{\rm c}(|C_j\rangle\langle C_j|)$ have the same entropy.
Subtracting $\sum_jp_jS(\hat\sigma_j)$ from both terms of $\Ic=S(\Nsig(\hat\rho))-S(\Nsig^{\rm c}(\hat\rho))$ gives $\chi_B-\chi_E$.
For the nonnegativity, let $D(\hat\sigma\|\hat\tau)={\rm Tr}\,\hat\sigma(\log_2\hat\sigma-\log_2\hat\tau)$ be the relative entropy, which
is nonnegative and vanishes only for $\hat\sigma=\hat\tau$. Since $\Nsig(\hat\rho)=\sum_jp_j\hat\sigma_j$,
\begin{align}
&\sum_jp_jD(\hat\sigma_j\|\Nsig(\hat\rho))\nonumber\\
=&-\sum_jp_jS(\hat\sigma_j)-{\rm Tr}\Big[\sum_jp_j\hat\sigma_j\log_2\Nsig(\hat\rho)\Big]\nonumber\\
=&S(\Nsig(\hat\rho))-\sum_jp_jS(\hat\sigma_j)=\chi_B\ge0,
\label{eq:sm_holevo_D}
\end{align}
and the same computation with $\Nsig^{\rm c}$ in place of $\Nsig$ gives $\chi_E\ge0$.
\end{proof}

\begin{lemma}\label{lem:sm_minent}
For $p=1/2$, $\chi_B\le\log_2(1+T_B)$ with $T_B=\frac12\|\Nsig(\hat\Delta)\|_1=\frac12\|\hat\sigma_0-\hat\sigma_1\|_1$ the trace
distance between the two codeword outputs.
\end{lemma}
\begin{proof}
For any state $\hat\tau$, writing $\log_2\hat\sigma_j-\log_2\hat\tau=(\log_2\hat\sigma_j-\log_2\Nsig(\hat\rho))+(\log_2\Nsig(\hat\rho)-\log_2\hat\tau)$
inside each relative entropy and using $\sum_j\frac12\hat\sigma_j=\Nsig(\hat\rho)$ in the second term,
\begin{align}
\sum_j\tfrac12D(\hat\sigma_j\|\hat\tau)&=\sum_j\tfrac12D(\hat\sigma_j\|\Nsig(\hat\rho))\nonumber\\
&\quad+{\rm Tr}\big[\Nsig(\hat\rho)\big(\log_2\Nsig(\hat\rho)-\log_2\hat\tau\big)\big]\nonumber\\
&=\chi_B+D(\Nsig(\hat\rho)\|\hat\tau)\ \ge\ \chi_B,
\label{eq:sm_donald}
\end{align}
by Eq.~\eqref{eq:sm_holevo_D} and Klein's inequality. So $\chi_B$ is bounded by $\sum_j\frac12D(\hat\sigma_j\|\hat\tau)$ for every
$\hat\tau$, and it remains to choose $\hat\tau$. 
For a Hermitian operator $\hat X=\sum_ix_i|i\rangle\langle i|$, $|\hat X|=\sqrt{\hat X^2}=\sum_i|x_i||i\rangle\langle i|$, so that
$\pm\hat X\le|\hat X|$ and ${\rm Tr}|\hat X|=\|\hat X\|_1$, where $\hat A\le\hat B$ means that $\hat B-\hat A$ is positive semidefinite.
Both outputs then satisfy $\hat\sigma_j=\Nsig(\hat\rho)+(-1)^j\frac12\Nsig(\hat\Delta)\le\hat M:=\Nsig(\hat\rho)+\frac12|\Nsig(\hat\Delta)|$,
and ${\rm Tr}\,\hat M=1+T_B$. If $\hat\sigma\le\lambda\hat\tau$ for a state $\hat\sigma$, a state $\hat\tau$ and a number $\lambda>0$,
then, since the logarithm is operator monotone \cite{Bhatia1997}, $\log_2\hat\sigma\le\log_2\lambda+\log_2\hat\tau$ on the support of
$\hat\sigma$, and taking the trace against $\hat\sigma$ gives $D(\hat\sigma\|\hat\tau)\le\log_2\lambda$. With $\hat\tau=\hat M/(1+T_B)$
and $\lambda=1+T_B$ this holds for both $\hat\sigma_j$, and Eq.~\eqref{eq:sm_donald} gives the claim.
\end{proof}

\begin{lemma}[Uhlmann \cite{Uhlmann1976, NielsenChuang2010}]\label{lem:sm_uhlmann_thm}
Let $\hat\omega,\hat\omega'$ be states of a system $S$ and $\phi,\phi'\in\mathcal H_P\otimes\mathcal H_S$ purifications of them,
${\rm Tr}_P|\phi\rangle\langle\phi|=\hat\omega$ and ${\rm Tr}_P|\phi'\rangle\langle\phi'|=\hat\omega'$. Then
\begin{equation}
\mathcal F(\hat\omega,\hat\omega')=\max_{\hat W}\big|\langle\phi'|(\hat W\otimes\hat1_S)|\phi\rangle\big|,
\label{eq:sm_uhlmann_thm}
\end{equation}
the maximum over the operators $\hat W$ on $\mathcal H_P$ with $\|\hat W\|_\infty\le1$. As a result, the fidelity of two states is the largest overlap between purifications of them.
\end{lemma}
\begin{proof}
We first express the trace norm as a maximum. Let $\hat X=\sum_is_i|v_i\rangle\langle u_i|$ be the singular value decomposition of an
operator $\hat X$ ($s_i\ge0$, $\{u_i\}$ and $\{v_i\}$ orthonormal), so that $\|\hat X\|_1=\sum_is_i$. If $\|\hat W\|_\infty\le1$, then
$|\langle u|\hat W|v\rangle|\le\|\hat Wv\|\le1$ for all unit vectors $u,v$, so
$|{\rm Tr}(\hat W\hat X)|=|\sum_is_i\langle u_i|\hat W|v_i\rangle|\le\sum_is_i$, with equality for $\hat W=\sum_i|u_i\rangle\langle v_i|$. Hence
\begin{equation}
\|\hat X\|_1=\max\big\{|{\rm Tr}(\hat W\hat X)|:\|\hat W\|_\infty\le1\big\}.
\label{eq:sm_trnorm}
\end{equation}
Next, write $\hat\omega=\sum_i\lambda_i|e_i\rangle\langle e_i|$ in an eigenbasis $\{|e_i\rangle\}$ of $\mathcal H_S$ and expand
$|\phi\rangle=\sum_i|\tilde a_i\rangle|e_i\rangle$ in this basis, with $|\tilde a_i\rangle\in\mathcal H_P$. Then
${\rm Tr}_P|\phi\rangle\langle\phi|=\sum_{i,j}\langle\tilde a_j|\tilde a_i\rangle|e_i\rangle\langle e_j|=\hat\omega$ forces
$\langle\tilde a_j|\tilde a_i\rangle=\lambda_i\delta_{ij}$, so that $|\tilde a_i\rangle=0$ when $\lambda_i=0$ and
$|\phi\rangle=\sum_{i:\lambda_i>0}\sqrt{\lambda_i}|a_i\rangle|e_i\rangle$ with $|a_i\rangle=|\tilde a_i\rangle/\sqrt{\lambda_i}$ orthonormal. In the same way
$|\phi'\rangle=\sum_j\sqrt{\mu_j}|b_j\rangle|f_j\rangle$ with $\hat\omega'=\sum_j\mu_j|f_j\rangle\langle f_j|$ and $\{|b_j\rangle\}$ orthonormal.
Therefore
\begin{align}
\langle\phi'|(\hat W\otimes\hat1_S)|\phi\rangle&=\sum_{i,j}\sqrt{\mu_j}\sqrt{\lambda_i}\,\langle b_j|\hat W|a_i\rangle\langle f_j|e_i\rangle\nonumber\\
&={\rm Tr}\big(\hat Y\sqrt{\hat\omega'}\sqrt{\hat\omega}\big),\nonumber\\
\hat Y&=\sum_{i,j}\langle b_j|\hat W|a_i\rangle\,|e_i\rangle\langle f_j|.
\label{eq:sm_uhl_Y}
\end{align}
Reading off the matrix elements of $\hat Y$ gives
$\langle e_i|\hat Y|f_j\rangle=\langle b_j|\hat W|a_i\rangle=:M_{ji}$, where $M$ is the matrix of $\hat W$ between the orthonormal
families $\{|a_i\rangle\}$ and $\{|b_j\rangle\}$, so the matrix of $\hat Y$ in the bases $\{|e_i\rangle\}$, $\{|f_j\rangle\}$ is the
transpose $M^{\mathsf T}$. A matrix and its transpose have the same singular values, and restricting $\hat W$ to
orthonormal families cannot increase its largest singular value, so $\|\hat Y\|_\infty\le\|\hat W\|_\infty\le1$.
From Eq.~\eqref{eq:sm_trnorm}, $|\langle\phi'|(\hat W\otimes\hat1_S)|\phi\rangle|\le\|\sqrt{\hat\omega'}\sqrt{\hat\omega}\|_1=\|\sqrt{\hat\omega}\sqrt{\hat\omega'}\|_1
=\mathcal F(\hat\omega,\hat\omega')$, the second equality because an operator and its adjoint have the same singular values. Equality can be
attained. Let $\sqrt{\hat\omega'}\sqrt{\hat\omega}=\sum_ms_m|v_m\rangle\langle u_m|$ be the singular value decomposition and
$\hat Y_0:=\sum_m|u_m\rangle\langle v_m|$ such that ${\rm Tr}(\hat Y_0\sqrt{\hat\omega'}\sqrt{\hat\omega})=\|\sqrt{\hat\omega'}\sqrt{\hat\omega}\|_1$. The $|v_m\rangle$ lie in the range of
$\sqrt{\hat\omega'}$, the span of the $|f_j\rangle$, and the $|u_m\rangle$ in the range of $\sqrt{\hat\omega}$, the span of the $|e_i\rangle$.
The operator $\hat W_0:=\sum_{i,j}\langle e_i|\hat Y_0|f_j\rangle\,|b_j\rangle\langle a_i|$ has $\|\hat W_0\|_\infty=\|\hat Y_0\|_\infty=1$ and,
inserted in Eq.~\eqref{eq:sm_uhl_Y}, gives $\hat Y=\hat Y_0$, hence $|\langle\phi'|(\hat W_0\otimes\hat1_S)|\phi\rangle|=\|\sqrt{\hat\omega'}\sqrt{\hat\omega}\|_1$.
\end{proof}

\begin{lemma}\label{lem:sm_uhlmann}
For unit vectors $\psi_k,\psi_l$ and any channel $\mathcal N$ with Stinespring isometry $V$,
\begin{equation}
\|\mathcal N(|\psi_k\rangle\langle\psi_l|)\|_1=\mathcal F\big(\mathcal N^{\rm c}(|\psi_k\rangle\langle\psi_k|),\mathcal N^{\rm c}(|\psi_l\rangle\langle\psi_l|)\big).
\label{eq:sm_uhlmann}
\end{equation}
Hence, a coherence between two components survives the channel exactly to the extent that the environment cannot distinguish the two
components.
\end{lemma}
\begin{proof}
For every operator $\hat W$ on $\mathcal H_B$,
\begin{align}
{\rm Tr}\big[\hat W\,\mathcal N(|\psi_k\rangle\langle\psi_l|)\big]&={\rm Tr}\big[\hat W\,{\rm Tr}_E(V|\psi_k\rangle\langle\psi_l|V^\dagger)\big]\nonumber\\
&=\langle V\psi_l|(\hat W\otimes\hat 1_E)|V\psi_k\rangle,
\label{eq:sm_uhl_overlap}
\end{align}
so Eq.~\eqref{eq:sm_trnorm} gives $\|\mathcal N(|\psi_k\rangle\langle\psi_l|)\|_1=\max_{\hat W}|\langle V\psi_l|(\hat W\otimes\hat1_E)|V\psi_k\rangle|$
over $\|\hat W\|_\infty\le1$. The vectors $V\psi_k,V\psi_l\in\mathcal H_B\otimes\mathcal H_E$ are purifications of
$\mathcal N^{\rm c}(|\psi_k\rangle\langle\psi_k|)={\rm Tr}_B(V|\psi_k\rangle\langle\psi_k|V^\dagger)$ and of
$\mathcal N^{\rm c}(|\psi_l\rangle\langle\psi_l|)$, with the output $B$ as the purifying system, so by Lemma~\ref{lem:sm_uhlmann_thm} with
$P=B$ and $S=E$ this maximum is the fidelity of the two environment states.
\end{proof}

Next we express the codeword difference in terms of the components. Let $|\psi_k\rangle=\hat R(2\pi k/3)\hat D(\alpha)\hat S(r)|0\rangle$ for $k=0,1,2$ the three components of
the code, $\omega=e^{2\pi i/3}$, and $\kappa=\max_{k\ne l}|\langle\psi_k|\psi_l\rangle|$ the largest overlap between two components.
Then $|C_j\rangle=(3N_j)^{-1}\sum_k\omega^{-jk}|\psi_k\rangle$ with
$9N_j^2=3+\sum_{k\ne l}\omega^{-j(k-l)}\langle\psi_l|\psi_k\rangle$, so that
\begin{equation*}
\hat\Delta=\sum_{k,l}c_{kl}|\psi_k\rangle\langle\psi_l|,\quad c_{kl}=a_0-\omega^{l-k}a_1,\quad a_j=\frac1{9N_j^2}.
\label{eq:sm_delta}
\end{equation*}
\begin{lemma}\label{lem:sm_TB}
Let $\kappa<1/2$ and $\mathcal F_{kl}=\|\Nsig(|\psi_k\rangle\langle\psi_l|)\|_1$ for $k\ne l$. Then
\begin{equation}
T_B\le\Big[\frac{\sqrt3}{1-2\kappa}+\frac{4\kappa}{1-4\kappa^2}\Big]\mathcal F_{01}+\frac{2\kappa}{1-4\kappa^2}.
\label{eq:sm_TB}
\end{equation}
\end{lemma}
\begin{proof}
Since $|\sum_{k\ne l}\omega^{-j(k-l)}\langle\psi_l|\psi_k\rangle|\le6\kappa$, the normalizations satisfy $9N_j^2\in[3-6\kappa,\,3+6\kappa]$, so
$a_j\in[a_-,a_+]$ with $a_\pm=1/[3(1\mp2\kappa)]$, where $\kappa<1/2$ keeps $a_+$ finite. The triangle inequality gives $\|\Nsig(\hat\Delta)\|_1\le\sum_{k\ne l}|c_{kl}|\mathcal F_{kl}+\sum_k|c_{kk}|$, using
$\|\Nsig(|\psi_k\rangle\langle\psi_k|)\|_1=1$. The six $\mathcal F_{kl}$ are equal: $\mathcal F_{kl}=\mathcal F_{lk}$ because an operator
and its adjoint have the same trace norm, and $\mathcal F_{kl}=\mathcal F_{k+1,l+1}$ because $\hat R(2\pi/3)$ maps $|\psi_k\rangle$ to
$|\psi_{k+1}\rangle$ and $\Nsig$ is covariant under rotations, $\Nsig(\hat R\hat X\hat R^\dagger)=\hat R\Nsig(\hat X)\hat R^\dagger$.
Then $|c_{kk}|=|a_0-a_1|\le a_+-a_-=\frac{4\kappa}{3(1-4\kappa^2)}$ and
$|c_{kl}|\le|a_0-\omega^{l-k}a_0|+|a_0-a_1|\le\sqrt3a_++(a_+-a_-)$ for $k\ne l$, since $|1-\omega^{\pm1}|=\sqrt3$. Inserting and
halving gives Eq.~\eqref{eq:sm_TB}.
\end{proof}

\begin{lemma}\label{lem:sm_pairF}
For two components of the code, with $s(r)=\frac14(e^{2r}+3e^{-2r})$,
\begin{equation}
\mathcal F_{01}=F_0(r)\,e^{-\gamma(r)\alpha^2},\qquad\gamma(r)=\frac{3\sigma^2}{1+2\sigma^2s(r)},
\label{eq:sm_pairF}
\end{equation}
where  $F_0(r)\le1$ is given in Eq.~\eqref{eq:sm_F0} below.
\end{lemma}
\begin{proof}
By Lemma~\ref{lem:sm_uhlmann}, $\mathcal F_{01}$ is the fidelity of the two states $\Nsig^{\rm c}(|\psi_0\rangle\langle\psi_0|)$ and
$\Nsig^{\rm c}(|\psi_1\rangle\langle\psi_1|)$. Since the $|\psi_k\rangle\langle\psi_k|$ are Gaussian and $\Nsig^{\rm c}$ is a Gaussian
channel, these two states are Gaussian. Let $\mathbf V^E_k$ be the covariance matrix of $\Nsig^{\rm c}(|\psi_k\rangle\langle\psi_k|)$,
$k=0,1$, and $\boldsymbol\delta$ the difference of their means. Their fidelity reads \cite{Banchi2015}
\begin{equation}
\mathcal F_{01}=F_0(\mathbf V^E_0,\mathbf V^E_1)\,\exp\!\big[-\tfrac14\boldsymbol\delta^{\mathsf T}(\mathbf V^E_0+\mathbf V^E_1)^{-1}\boldsymbol\delta\big],
\label{eq:sm_bbp}
\end{equation}
where $F_0$ is a function of the two covariance matrices given in closed
form in Ref.~\cite{Banchi2015}. It remains to compute the means and covariance matrices of the two environment states and to evaluate
Eq.~\eqref{eq:sm_bbp}.

Write $\hat{\mathbf r}=(\hat x,\hat p)^{\mathsf T}$ for the quadrature pair of a mode. The component $|\psi_k\rangle$ has mean
$\bar{\mathbf r}_k=(\bar x_k,\bar p_k)^{\mathsf T}=\sqrt2\,\alpha\,(\cos\theta_k,\sin\theta_k)^{\mathsf T}$ with $\theta_k=2\pi k/3$, and
covariance matrix
\begin{equation}
    \begin{aligned}
\mathbf V_k&=\begin{pmatrix}V^k_{xx}&V^k_{xp}\\V^k_{xp}&V^k_{pp}\end{pmatrix}
=\tfrac12\mathbf R_k\begin{pmatrix}e^{-2r}&0\\0&e^{2r}\end{pmatrix}\mathbf R_k^{\mathsf T},\\
\mathbf R_k&=\begin{pmatrix}\cos\theta_k&-\sin\theta_k\\\sin\theta_k&\cos\theta_k\end{pmatrix}.
    \end{aligned}
\label{eq:sm_Vk}
\end{equation}

We use the dilation in Eq.~\eqref{eq:dilation_main} of the main text. With the action of the SUM gates given there, $\hat U$ maps the six
quadratures to
\begin{align}
\hat x_1'&=\hat x_1+\hat x_2,&\hat p_1'&=\hat p_1+\hat p_3,\nonumber\\
\hat x_2'&=\hat x_2,&\hat p_2'&=\hat p_2-\hat p_1,\nonumber\\
\hat x_3'&=\hat x_3-\hat x_1-\hat x_2,&\hat p_3'&=\hat p_3,
\label{eq:sm_envquad}
\end{align}
where mode $1$ is the receiver's output and modes $2$, $3$ the environment. For the input $|\psi_k\rangle\langle\psi_k|$ with the moments
\eqref{eq:sm_Vk}, Eq.~\eqref{eq:sm_envquad} gives the environment state the mean $(0,\,-\bar p_k,\,-\bar x_k,\,0)^{\mathsf T}$ and, in the
quadrature ordering $(\hat x_2',\hat p_2',\hat x_3',\hat p_3')$, the covariance matrix
\begin{equation}
\mathbf V^E_k=\begin{pmatrix}
\sigma^2&0&-\sigma^2&0\\
0&\frac1{4\sigma^2}+V^k_{pp}&V^k_{xp}&0\\
-\sigma^2&V^k_{xp}&\frac1{4\sigma^2}+\sigma^2+V^k_{xx}&0\\
0&0&0&\sigma^2
\end{pmatrix}.
\label{eq:sm_VE}
\end{equation}

The mean difference is $\boldsymbol\delta=(0,-\Delta p,-\Delta x,0)^{\mathsf T}$ with
$(\Delta x,\Delta p)^{\mathsf T}=\bar{\mathbf r}_0-\bar{\mathbf r}_1=\sqrt6\,\alpha\,\hat{\mathbf c}$, $\hat{\mathbf c}=(\frac{\sqrt3}2,-\frac12)^{\mathsf T}$.
To evaluate the exponent write $\boldsymbol\delta^{\mathsf T}(\mathbf V^E_0+\mathbf V^E_1)^{-1}\boldsymbol\delta=\boldsymbol\delta^{\mathsf T}\mathbf y$
with $(\mathbf V^E_0+\mathbf V^E_1)\,\mathbf y=\boldsymbol\delta$, $\mathbf y=(y_1,y_2,y_3,y_4)^{\mathsf T}$. By Eq.~\eqref{eq:sm_VE} the
$\hat x_2'$ row of this system reads $2\sigma^2(y_1-y_3)=0$ and the $\hat p_3'$ row $2\sigma^2y_4=0$, so $y_1=y_3$ and $y_4=0$. The two remaining rows reduce to
\begin{equation*}
\Big(\frac1{2\sigma^2}\mathbf I_2+\mathbf V_0+\mathbf V_1\Big)\begin{pmatrix}y_3\\y_2\end{pmatrix}
=-\begin{pmatrix}\Delta x\\\Delta p\end{pmatrix}=-\sqrt6\,\alpha\,\hat{\mathbf c}.
\end{equation*}
Hence
$$
\boldsymbol\delta^{\mathsf T}\mathbf y=-\Delta x\,y_3-\Delta p\,y_2=6\alpha^2\,\hat{\mathbf c}^{\mathsf T}(\frac1{2\sigma^2}\mathbf I_2+\mathbf V_0+\mathbf V_1)^{-1}\hat{\mathbf c}.
$$
Finally $\hat{\mathbf c}$ is an eigenvector of $\mathbf V_0+\mathbf V_1$ with eigenvalue $s=\frac14(e^{2r}+3e^{-2r})$. To see that, we note the reflection
about the bisector of the two components exchanges $\mathbf V_0$ and $\mathbf V_1$, so the eigenvectors of their sum are the bisector and
its normal $\hat{\mathbf c}$, and $s$ is the sum of the variances of the two components along $\hat{\mathbf c}$. Since $\hat{\mathbf c}$
makes an angle of $30^\circ$ with the axis $\theta_k$ of either component, each contributes $\frac12(\frac34e^{-2r}+\frac14e^{2r})$ and
$s=\frac14(e^{2r}+3e^{-2r})$ follows. Hence
\begin{equation*}
\tfrac14\boldsymbol\delta^{\mathsf T}(\mathbf V^E_0+\mathbf V^E_1)^{-1}\boldsymbol\delta=\frac{6\alpha^2}{4\,\big(\frac1{2\sigma^2}+s\big)}
=\frac{3\sigma^2\alpha^2}{1+2\sigma^2s}=\gamma(r)\alpha^2 .
% \label{eq:sm_expo}
\end{equation*}
Let $s'(r)=\frac14(3e^{2r}+e^{-2r})$ be the other eigenvalue of $\mathbf V_0+\mathbf V_1$, the summed variance of the
two components perpendicular to $\hat{\mathbf c}$, so that $s+s'=2\cosh2r$ and $ss'=\det(\mathbf V_0+\mathbf V_1)$. The closed form of
Ref.~\cite{Banchi2015}, evaluated for the two matrices \eqref{eq:sm_VE}, gives
\begin{align}
F_0(r)^2&=\frac{\sigma^2\sqrt B+\sqrt{A+\sigma^4B}}{A},\nonumber\\
A&=(1+2\sigma^2s)(1+2\sigma^2s'),\nonumber\\
B&=4+\sinh^22r+8\sigma^2\cosh2r+4\sigma^4ss'.
\label{eq:sm_F0}
\end{align}
Equation~\eqref{eq:sm_F0} is even in $r$, gives $F_0=1$ for $r=0$, and
$F_0<1$ otherwise.
\end{proof}

\begin{proposition}\label{prop:sm_bound}
For the code of Eq.~\eqref{eq:sqcat} with $m=3$ and $p=1/2$, and for all $\alpha>0$, $r\in\mathbb R$ and
$\sigma^2\le\frac12$,
\begin{equation}
\Ic\le\log_2\!\big(1+4\,e^{-\gamma(r)\alpha^2}\big),
\label{eq:sm_cor}
\end{equation}
with $\gamma(r)$ of Eq.~\eqref{eq:sm_pairF}. This is Eq.~\eqref{eq:sqcat_bound} of the main text.
\end{proposition}
\begin{proof}
Write $E=e^{-\gamma\alpha^2}$. We split the proof into two cases according to the size of $E$.

\emph{Large $E$.} If $4E\ge1$, the right-hand side of Eq.~\eqref{eq:sm_cor} is at least $\log_22=1$ bit. On the other hand
$T_B=\frac12\|\hat\sigma_0-\hat\sigma_1\|_1\le\frac12(\|\hat\sigma_0\|_1+\|\hat\sigma_1\|_1)=1$ by the triangle inequality and $\|\hat\sigma_j\|_1={\rm Tr}\,\hat\sigma_j=1$. So Lemmas~\ref{lem:sm_holevo} and \ref{lem:sm_minent} give
$\Ic\le\chi_B\le\log_2(1+T_B)\le1$ for every $\alpha$ and $r$, and Eq.~\eqref{eq:sm_cor} holds.

\emph{Small $E$.} Let $4E<1$. We first show that the overlap is then small enough for Lemma~\ref{lem:sm_TB}. The components are pure
Gaussian states, so their overlap is their fidelity, Eq.~\eqref{eq:sm_bbp} with the covariance matrices $\mathbf V_0,\mathbf V_1$ of
Eq.~\eqref{eq:sm_Vk}, for which $F_0(\mathbf V_0,\mathbf V_1)=\det(\mathbf V_0+\mathbf V_1)^{-1/4}$ \cite{Banchi2015}, and the mean
difference $\sqrt6\,\alpha\,\hat{\mathbf c}$. With $\hat{\mathbf c}$ an eigenvector of $\mathbf V_0+\mathbf V_1$ with eigenvalue $s$ (as in the
proof of Lemma~\ref{lem:sm_pairF}) and $\det(\mathbf V_0+\mathbf V_1)=ss'$,
\begin{equation}
\kappa=|\langle\psi_0|\psi_1\rangle|=(ss')^{-1/4}\,e^{-3\alpha^2/(2s)}.
\label{eq:sm_kappa}
\end{equation}
The overlap decays faster in $\alpha$ than $E$, because $\frac3{2s}-\gamma=\frac{3}{2s(1+2\sigma^2s)}>0$, that is,
$e^{-3\alpha^2/(2s)}=E^{\,3/(2s\gamma)}=E^{\,1+1/(2\sigma^2s)}$. Hence
\begin{equation}
\frac\kappa E=(ss')^{-1/4}\,E^{1/(2\sigma^2s)}\le\Big(\frac14+\frac{s^2}3\Big)^{-1/4}4^{-1/s}\le0.47,
\label{eq:sm_kapratio}
\end{equation}
where we used $E<\frac14$ and $2\sigma^2\le1$ in the exponent, and $ss'=\frac14(1+3\cosh^22r)\ge\frac14+\frac{s^2}3$, which follows from
$s\le\frac34(e^{2r}+e^{-2r})=\frac32\cosh2r$. The last number is the maximum over $s>0$ of the function of $s$ in the middle, attained
near $s=3$. Thus $\kappa\le E/2<\frac18$.

In particular $\kappa<1/2$, so Lemma~\ref{lem:sm_TB} applies. Lemmas~\ref{lem:sm_holevo} and \ref{lem:sm_minent} give
$\Ic\le\log_2(1+T_B)$, Lemma~\ref{lem:sm_TB} bounds $T_B$ in terms of $\mathcal F_{01}$ and $\kappa$, and Lemma~\ref{lem:sm_pairF} gives
$\mathcal F_{01}=F_0E$ with $F_0\le1$. Together,
\begin{align}
\Ic\le\log_2\!\Big(1&+\Big[\frac{\sqrt3}{1-2\kappa}+\frac{4\kappa}{1-4\kappa^2}\Big]F_0(r)\,E\nonumber\\
&+\frac{2\kappa}{1-4\kappa^2}\Big).
\label{eq:sm_prop}
\end{align}
Finally we replace the $\kappa$-dependent coefficients by constants. From $\kappa<\frac18$, $\frac1{1-2\kappa}\le\frac43$ and
$\frac1{1-4\kappa^2}\le\frac{16}{15}$, so $\frac{\sqrt3}{1-2\kappa}\le\frac{4\sqrt3}3$ and $\frac{4\kappa}{1-4\kappa^2}\le\frac8{15}$, and
from $\kappa\le E/2$, $\frac{2\kappa}{1-4\kappa^2}\le\frac{16}{15}E$. With $F_0\le1$ the argument of the logarithm in Eq.~\eqref{eq:sm_prop}
is at most $1+(\frac{4\sqrt3}3+\frac8{15}+\frac{16}{15})E\le1+4E$.
\end{proof}

\smsection{The probe bound $B_{\rm probe}$}\label{sm:record}

In this section we fill the gaps in the proof of Eq.~\eqref{eq:Brec} of the main text. We prove Eq.~\eqref{eq:cc_main}, the condition
under which the extension $\mathcal T_\phi$ is degradable, and Eqs.~\eqref{eq:mixture_main_alt}--\eqref{eq:Brec}, the reduction to thermal
inputs and the evaluation of the bound. 

\smsubsection{The extension and its complement as Gaussian channels}\label{sm:rec_gauss}
As discussed in the main text, $\mathcal T_\phi$ and $\mathcal T_\phi^{\rm c}$ are Gaussian channels, characterized by the pairs
$(\mathbf X,\mathbf Y)$ and $(\mathbf X^{\rm c},\mathbf Y^{\rm c})$ respectively. Since Eq.~\eqref{eq:record_main} couples $x$'s to $x$'s
and $p$'s to $p$'s, we work in the basis $(\hat x_1,\hat x_2,\hat x_3,\hat x_4,\hat p_1,\hat p_2,\hat p_3,\hat p_4)$, all $x$ quadratures
first, as indicated by the symplectic form in Eq.~\eqref{eq:deg_cond_main}. In this basis the symplectic matrix of $\hat U_\phi$, defined
by $\hat U_\phi^\dagger\hat{\mathbf r}\hat U_\phi=\mathbf S\hat{\mathbf r}$ with $\hat{\mathbf r}$ the vector of the eight quadratures, is read
off Eq.~\eqref{eq:record_main} as $\mathbf S=\mathbf S_x\oplus\mathbf S_p$,
\begin{equation}
\mathbf S_x=\begin{pmatrix}1&1&0&0\\0&1&0&0\\-1&-1&1&0\\-\phi&-\phi&\phi&1\end{pmatrix},\qquad
\mathbf S_p=\begin{pmatrix}1&0&1&0\\-1&1&0&0\\0&0&1&-\phi\\0&0&0&1\end{pmatrix}.
\label{eq:S_Uphi}
\end{equation}
We have 
$\mathbf S_x\mathbf S_p^{\mathsf T}=\mathbf I_4$, which is the symplectic condition $\mathbf S\mathbf\Omega\mathbf S^{\mathsf T}=\mathbf\Omega$
for a block-diagonal $\mathbf S$ in this basis.

The covariance matrix of $\hat\rho\otimes|X\rangle\langle X|\otimes|P\rangle\langle P|\otimes|0\rangle\langle0|$ reads, in the same basis,
\begin{align}
\mathbf V_{\rm in}&=\begin{pmatrix}\mathbf D_x&\mathbf C\\ \mathbf C&\mathbf D_p\end{pmatrix},\qquad
\mathbf C={\rm diag}\big(V_{xp},0,0,0\big),\nonumber\\
\mathbf D_x&={\rm diag}\big(V_{xx},\sigma^2,\tfrac1{4\sigma^2},\tfrac12\big),\nonumber\\
\mathbf D_p&={\rm diag}\big(V_{pp},\tfrac1{4\sigma^2},\sigma^2,\tfrac12\big),
\label{eq:Vin}
\end{align}
where 
\begin{align}
\mathbf V_{\hat\rho}=\big(\begin{smallmatrix}V_{xx}&V_{xp}\\V_{xp}&V_{pp}\end{smallmatrix}\big)
\end{align}
is the covariance matrix of the
input. The entries $\sigma^2$, $1/4\sigma^2$ are the variances of the two squeezed vacua, and $\frac12$ those of the probe's vacuum. After the channel the covariance
matrix is $\mathbf V_{\rm out}=\mathbf S\mathbf V_{\rm in}\mathbf S^{\mathsf T}$, with blocks
\begin{equation}
\mathbf V_{\rm out}^{xx}=\mathbf S_x\mathbf D_x\mathbf S_x^{\mathsf T},\quad
\mathbf V_{\rm out}^{pp}=\mathbf S_p\mathbf D_p\mathbf S_p^{\mathsf T},\quad
\mathbf V_{\rm out}^{xp}=\mathbf S_x\mathbf C\mathbf S_p^{\mathsf T}.
\label{eq:Vout}
\end{equation}
Let the covariance matrices for the receiver and environment be $\mathbf V_B=\mathbf X\mathbf V_{\hat\rho}\mathbf X^{\mathsf T}+\mathbf Y$ and 
$\mathbf V_E=\mathbf X^{\rm c}\mathbf V_{\hat\rho}\mathbf X^{{\rm c}\mathsf T}
+\mathbf Y^{\rm c}$ respectively, which can be read off from $\mathbf V_{\rm out}$ by restricting to modes 1,4 and 2,3 respectively. With explicit calculation, we have
\begin{align}
\mathbf X&=\mathbf X_x\oplus\mathbf X_p,\qquad \mathbf Y=\mathbf Y_x\oplus\mathbf Y_p,\nonumber\\
\mathbf X_x&=\begin{pmatrix}1\\ -\phi\end{pmatrix},\quad
\mathbf Y_x=\begin{pmatrix}\sigma^2&-\phi\,\sigma^2\\ -\phi\,\sigma^2&\phi^2\sigma^2+\dfrac{\phi^2}{4\sigma^2}+\dfrac12\end{pmatrix},\nonumber\\
\mathbf X_p&=\begin{pmatrix}1\\ 0\end{pmatrix},\quad
\mathbf Y_p=\begin{pmatrix}\sigma^2&0\\ 0&\tfrac12\end{pmatrix},
\label{eq:XY_rec}
\end{align}
and
\begin{align}
\mathbf X^{\rm c}&=\mathbf X^{\rm c}_x\oplus\mathbf X^{\rm c}_p,\qquad \mathbf Y^{\rm c}=\mathbf Y^{\rm c}_x\oplus\mathbf Y^{\rm c}_p,\nonumber\\
\mathbf X^{\rm c}_x&=\begin{pmatrix}0\\-1\end{pmatrix},\quad
\mathbf Y^{\rm c}_x=\begin{pmatrix}\sigma^2&-\sigma^2\\-\sigma^2&\sigma^2+\dfrac1{4\sigma^2}\end{pmatrix},\nonumber\\
\mathbf X^{\rm c}_p&=\begin{pmatrix}-1\\ 0\end{pmatrix},\quad
\mathbf Y^{\rm c}_p=\begin{pmatrix}\dfrac1{4\sigma^2}&0\\ 0&\sigma^2+\dfrac{\phi^2}2\end{pmatrix}.
\label{eq:XY_env}
\end{align}

\smsubsection{Proof of Eq.~\eqref{eq:cc_main}, the Gaussian degradability condition}\label{sm:rec_deg}
We now solve Eq.~\eqref{eq:deg_cond_main} of the main text. In particular, we prove that
\begin{align}
\mathbf X_{\mathcal G}\mathbf X&=\mathbf X^{\rm c},\qquad \mathbf X_{\mathcal G}\mathbf Y\mathbf X_{\mathcal G}^{\mathsf T}+\mathbf Y_{\mathcal G}=\mathbf Y^{\rm c},\nonumber\\
\mathbf H:=\mathbf Y_{\mathcal G}&+\tfrac{i}2\big(\mathbf\Omega-\mathbf X_{\mathcal G}\mathbf\Omega\mathbf X_{\mathcal G}^{\mathsf T}\big)\ge0 ,
\label{eq:deg_cond}
\end{align}
has solutions if and only if $\phi\ge\phi_c$, $\phi_c^2=8\sigma^6/(1-4\sigma^4)$. Throughout this subsection, we assume $0<\sigma<1/\sqrt2$ and use the following constants
\begin{align}
R&:=\frac{\phi^2}{4\sigma^2}+\frac12,\qquad \beta:=\frac1{4\sigma^2}-\sigma^2,\qquad M:=\frac1{\sqrt{1-4\sigma^4}},\nonumber\\
k&:=\frac{\phi\sigma}{\sqrt R},\qquad \lambda:=\sigma\sqrt{\frac{2\beta}R},
\label{eq:constants}
\end{align}
which satisfy
\begin{align}
4\sigma^2\beta&=\frac1{M^2},\qquad 4\sigma^4+\frac1{M^2}=1,\nonumber\\
\frac{k^2}{4\sigma^4}+\lambda^2M^2&=1,\qquad \frac{4\sigma^4M^2\lambda}{k}=\frac{\sqrt8\,\sigma^3M}{\phi}.
\label{eq:identities}
\end{align}
The case $\sigma\ge1/\sqrt2$ will be discussed at the end. 

The first condition fixes the first and third columns of $\mathbf X_{\mathcal G}$ in terms of the second and fourth,
$(\mathbf X_{\mathcal G})_{i1}=\phi(\mathbf X_{\mathcal G})_{i2}+(0,-1,0,0)_i$ and $(\mathbf X_{\mathcal G})_{i3}=(0,0,-1,0)_i$. Writing $a_i$ and $b_i$
for the entries of the second and fourth columns,
\begin{equation}
\mathbf X_{\mathcal G}=\begin{pmatrix}\phi\,a_1&a_1&0&b_1\\ \phi\,a_2-1&a_2&0&b_2\\ \phi\,a_3&a_3&-1&b_3\\ \phi\,a_4&a_4&0&b_4\end{pmatrix}.
\label{eq:Gform}
\end{equation}
The second condition defines $\mathbf Y_{\mathcal G}=\mathbf Y^{\rm c}-\mathbf X_{\mathcal G}\mathbf Y\mathbf X_{\mathcal G}^{\mathsf T}$ such that Eq.~\eqref{eq:deg_cond} reduces to the single condition on the eight real numbers $a_i,b_i$. Explicitly, by Eqs.~\eqref{eq:XY_rec}--\eqref{eq:XY_env} and \eqref{eq:Gform},
$\mathbf H=\mathbf Y_{\mathcal G}+\frac i2\mathbf\Lambda$ with the real symmetric matrix $\mathbf Y_{\mathcal G}$ and the real antisymmetric
matrix $\mathbf\Lambda:=\mathbf\Omega-\mathbf X_{\mathcal G}\mathbf\Omega\mathbf X_{\mathcal G}^{\mathsf T}$,
\begin{widetext}
\begin{align}
\mathbf Y_{\mathcal G}&=\begin{pmatrix}
\sigma^2-Ra_1^2-\frac12b_1^2 & -\sigma^2-Ra_1a_2-\frac12b_1b_2 & -Ra_1a_3-\frac12b_1b_3 & -Ra_1a_4-\frac12b_1b_4\\[2pt]
\cdot & \frac1{4\sigma^2}-Ra_2^2-\frac12b_2^2 & -Ra_2a_3-\frac12b_2b_3 & -Ra_2a_4-\frac12b_2b_4\\[2pt]
\cdot & \cdot & \beta-Ra_3^2-\frac12b_3^2 & -Ra_3a_4-\frac12b_3b_4\\[2pt]
\cdot & \cdot & \cdot & \sigma^2+\frac{\phi^2}2-Ra_4^2-\frac12b_4^2\end{pmatrix},
\label{eq:YG_full}\\
\mathbf\Lambda&=\begin{pmatrix}
0 & -(a_1b_2-a_2b_1) & 1+\phi a_1-(a_1b_3-a_3b_1) & -(a_1b_4-a_4b_1)\\[2pt]
\cdot & 0 & -1+\phi a_2-(a_2b_3-a_3b_2) & 1-(a_2b_4-a_4b_2)\\[2pt]
\cdot & \cdot & 0 & -\phi a_4-(a_3b_4-a_4b_3)\\[2pt]
\cdot & \cdot & \cdot & 0\end{pmatrix},
\label{eq:Lambda_full}
\end{align}
\end{widetext}
where the dots are fixed by symmetry. The principal submatrix of $\mathbf H$ on rows and columns $1,3$
involves only $a_1,b_1,a_3,b_3$:
\begin{align}
\mathbf H_{13}&=\begin{pmatrix}\sigma^2(1-r^2)&c+\tfrac i2K\\[2pt] c-\tfrac i2K&\beta(1-s^2)\end{pmatrix},
\label{eq:xblock}\\
c&:=-a_1a_3R-\tfrac12b_1b_3,\quad K:=1+\phi a_1-(a_1b_3-a_3b_1),\nonumber\\
r&:=\sqrt{a_1^2R+b_1^2/2}/\sigma,\quad s:=\sqrt{(a_3^2R+b_3^2/2)/\beta}.\nonumber
\end{align}

\emph{Necessity.} Suppose Eq.~\eqref{eq:deg_cond} has a solution. Then $\mathbf H_{13}\ge0$, and its diagonal gives $r,s\le1$. Since $a_1^2R\le\sigma^2r^2$, we have $\phi|a_1|\le kr$. The Cauchy--Schwarz inequality yields
\begin{align*}
    (a_1b_3-a_3b_1)^2&=\frac2R\big[(a_1\sqrt R)(b_3/\sqrt2)-(b_1/\sqrt2)(a_3\sqrt R)\big]^2 \\
    &\le\frac2R\,\sigma^2r^2\,\beta s^2=\lambda^2r^2s^2,
\end{align*}
such that
\begin{equation}
K\ \ge\ 1-kr-\lambda rs .
\label{eq:K_lb}
\end{equation}
The determinant of $\mathbf H_{13}$ is non-negative, hence $\sigma^2\beta(1-r^2)(1-s^2)-c^2-\frac14K^2\ge0$. With $4\sigma^2\beta=1/M^2$ and Eq.~\eqref{eq:K_lb}
\begin{equation}
\frac{\sqrt{(1-r^2)(1-s^2)}}{M}\ \ge\ |K|\ \ge\ K\ \ge\ 1-kr-\lambda rs ,
\label{eq:det_cond}
\end{equation}
that is,
\begin{equation}
\Gamma(r,s):=kr+\lambda rs+\frac{\sqrt{(1-r^2)(1-s^2)}}{M}\ \ge\ 1 .
\label{eq:Gamma_ge1}
\end{equation}
On the other hand, by the Cauchy--Schwarz inequality
\begin{align}
\Gamma(r,s)&=r\,(k+\lambda s)+\sqrt{1-r^2}\,\frac{\sqrt{1-s^2}}M\ \le\ \sqrt{f(s)},\nonumber\\
f(s)&:=(k+\lambda s)^2+\frac{1-s^2}{M^2}.
\label{eq:cs_f}
\end{align}
Completing the square with Eq.~\eqref{eq:identities}, we have
\begin{align*}
f(s)&=1-\frac{k^2}{4\sigma^4M^2}\,(s-s_0)^2,\\
s_0&:=\frac{4\sigma^4M^2\lambda}{k}=\frac{\sqrt8\,\sigma^3M}{\phi}.
\end{align*}
So $\Gamma\le1$ on $[0,1]^2$, with equality only if $s=s_0$. Together with Eq.~\eqref{eq:Gamma_ge1}, a solution requires $s_0\le1$, that is
\begin{equation}
\phi\ \ge\ \phi_c:=\sqrt8\,\sigma^3M,\qquad \phi_c^2=\frac{8\sigma^6}{1-4\sigma^4},
\label{eq:phic_def}
\end{equation}
which is Eq.~\eqref{eq:cc_main}. For $\phi<\phi_c$ no choice of the $a_i,b_i$ makes $\mathbf H_{13}$, hence $\mathbf H$, positive
semidefinite.

\emph{Sufficiency.} Let $\phi\ge\phi_c$. Take $a_1=-4\sigma^4/\phi$, $a_2=\phi/(\phi^2+2\sigma^2)$, $b_3=-2\sigma^2/\phi$ and all other
$a_i,b_i$ zero, i.e.
\begin{equation}
\mathbf X_{\mathcal G}=\begin{pmatrix}-4\sigma^4&-\dfrac{4\sigma^4}{\phi}&0&0\\[4pt] -\dfrac{2\sigma^2}{\phi^2+2\sigma^2}&\dfrac{\phi}{\phi^2+2\sigma^2}&0&0\\[4pt]
0&0&-1&-\dfrac{2\sigma^2}{\phi}\\[4pt] 0&0&0&0\end{pmatrix}.
\label{eq:degmap_X}
\end{equation}
With
\begin{align}
K&=1+\phi a_1-a_1b_3=1-4\sigma^4-\frac{8\sigma^6}{\phi^2}\nonumber\\
&=(1-4\sigma^4)\Big(1-\frac{\phi_c^2}{\phi^2}\Big)\ \ge\ 0
\label{eq:K_value}
\end{align}
and $4\sigma^2R=\phi^2+2\sigma^2$, the second condition gives
\begin{align}
\mathbf Y_{\mathcal G}&=\mathbf Y^{\rm c}-\mathbf X_{\mathcal G}\mathbf Y\mathbf X_{\mathcal G}^{\mathsf T}\nonumber\\
&={\rm diag}\Big(\sigma^2K,\ \frac1{2(\phi^2+2\sigma^2)},\ \frac{K}{4\sigma^2},\ \frac{\phi^2+2\sigma^2}2\Big),
\label{eq:degmap}
\end{align}
and $\mathbf H$ couples only the index pairs $\{1,3\}$ and $\{2,4\}$, with blocks
\begin{align}
\mathbf H_{13}&=K\begin{pmatrix}\sigma^2&\frac i2\\-\frac i2&\frac1{4\sigma^2}\end{pmatrix},\nonumber\\
\mathbf H_{24}&=\begin{pmatrix}\frac1{2(\phi^2+2\sigma^2)}&\frac i2\\-\frac i2&\frac{\phi^2+2\sigma^2}2\end{pmatrix}.
\label{eq:degmap_H}
\end{align}
Their eigenvalues are $0$ and $K(\sigma^2+1/4\sigma^2)\ge0$, and $0$ and
$\frac12(\phi^2+2\sigma^2)+\frac12(\phi^2+2\sigma^2)^{-1}>0$. Hence $\mathbf H\ge0$, and Eq.~\eqref{eq:deg_cond} has a solution for every
$\phi\ge\phi_c$. 

At $\phi=\phi_c$ one has
$K=0$, $a_2=4\sigma^4/\phi_c$ and $\phi_c^2+2\sigma^2=2\sigma^2M^2$, so $\mathbf Y_{\mathcal G}={\rm diag}(0,\frac1{4\sigma^2M^2},0,\sigma^2M^2)$ meaning that $\mathcal G$ adds a single squeezed vacuum.

For $\phi>\phi_c$, let $\Phi_{\eta,0}$ be the thermal attenuator of Eq.~\eqref{eq:XY_sm} with $\nu=0$ and $\eta:=\phi_c^2/\phi^2$. In the receiver's basis $(\hat x_1',\hat x_4',\hat p_1',\hat p_4')$, apply $\Phi_{\eta,0}$ to mode 4 which has 
$\mathbf X_\eta={\rm diag}(1,\sqrt\eta,1,\sqrt\eta)$ and $\mathbf Y_\eta=\frac{1-\eta}2{\rm diag}(0,1,0,1)$. Using the rule of composition of Gaussian channels, i.e., 
$$
(\mathbf X_2,\mathbf Y_2)\circ(\mathbf X_1,\mathbf Y_1)=(\mathbf X_2\mathbf X_1,\ \mathbf X_2\mathbf Y_1\mathbf X_2^{\mathsf T}+\mathbf Y_2),
$$
together with Eq.~\eqref{eq:XY_rec}, we have
\begin{align}
\mathbf X_\eta\mathbf X&=\begin{pmatrix}1\\-\sqrt\eta\,\phi\end{pmatrix}\oplus\begin{pmatrix}1\\0\end{pmatrix},\nonumber\\
\mathbf X_\eta\mathbf Y\mathbf X_\eta^{\mathsf T}+\mathbf Y_\eta&=
\begin{pmatrix}\sigma^2&-\sqrt\eta\,\phi\,\sigma^2\\-\sqrt\eta\,\phi\,\sigma^2&\eta\phi^2\sigma^2+\frac{\eta\phi^2}{4\sigma^2}+\frac12\end{pmatrix}\nonumber\\
&\quad\oplus\begin{pmatrix}\sigma^2&0\\0&\frac12\end{pmatrix}.
\label{eq:loss_composition}
\end{align}
These are the matrices of
Eq.~\eqref{eq:XY_rec} at coupling $\sqrt\eta\,\phi=\phi_c$. Hence
\begin{equation}
\mathcal T_{\phi_c}=({\rm id}_1\otimes\Phi_{\eta,0})\circ\mathcal T_\phi ,\qquad \eta=\frac{\phi_c^2}{\phi^2},
\label{eq:loss_on_F}
\end{equation}
and $Q(\mathcal T_{\phi_c})\le Q(\mathcal T_\phi)$ for $\phi\ge\phi_c$, since post-processing cannot increase the quantum capacity.

\emph{$\sigma\ge1/\sqrt2$.} Then $\beta=(1-4\sigma^4)/4\sigma^2\le0$, so the $(2,2)$ entry of $\mathbf H_{13}$ in Eq.~\eqref{eq:xblock} satisfies
\begin{equation}
\beta(1-s^2)=\beta-a_3^2R-\tfrac12b_3^2\ \le\ \beta\ \le\ 0 ,
\label{eq:sigma_large_1}
\end{equation}
with equality only if $\beta=0$ and $a_3=b_3=0$. In that case $c=0$, and $\mathbf H_{13}\ge0$ with a vanishing diagonal entry requires the
off-diagonal entry to vanish too, $K=1+\phi a_1=0$, i.e.\ $a_1=-1/\phi$. The $(1,1)$ entry then becomes, with $R/\phi^2=1/4\sigma^2+1/(2\phi^2)$
and $\beta=0$,
\begin{equation}
\sigma^2(1-r^2)=\sigma^2-\frac{R}{\phi^2}-\tfrac12b_1^2=-\frac1{2\phi^2}-\tfrac12b_1^2<0 .
\label{eq:sigma_large_2}
\end{equation}
So Eq.~\eqref{eq:deg_cond} has no solution for any $\phi$.

\smsubsection{Proof of Eq.~\eqref{eq:mixture_main_alt}}\label{sm:rec_mixture}
To prove Eq.~\eqref{eq:mixture_main_alt}, rewrite the displacement operator as $\hat D_\xi=e^{i\hat{\mathbf r}^{\mathsf T}\mathbf\Omega\xi}$ and let $\chi_{\hat\rho}(\xi):={\rm Tr}[\hat\rho\hat D_\xi]$ be the characteristic function, which determines the state. For the zero-mean Gaussian state $\hat\rho_{\mathbf V}$, we have $\chi_{\hat\rho_{\mathbf V}}(\xi)=\exp(-\frac12\xi^{\mathsf T}\mathbf\Omega^{\mathsf T}\mathbf V\mathbf\Omega\xi)$. Since
$\hat D_\alpha^\dagger\hat{\mathbf r}\hat D_\alpha=\hat{\mathbf r}+\alpha$, one has
$\hat D_\alpha^\dagger\hat D_\xi\hat D_\alpha=e^{i\alpha^{\mathsf T}\mathbf\Omega\xi}\hat D_\xi$, so the displaced state
$\hat D_\alpha\hat\rho_{\mathbf V}\hat D_\alpha^\dagger$ has characteristic function $e^{i\alpha^{\mathsf T}\mathbf\Omega\xi}\chi_{\hat\rho_{\mathbf V}}(\xi)$.
Averaging the phase over the Gaussian weight of Eq.~\eqref{eq:mixture_main_alt}, whose covariance matrix is $\mathbf C$, gives
$\exp(-\frac12\xi^{\mathsf T}\mathbf\Omega^{\mathsf T}\mathbf C\mathbf\Omega\xi)$, so the right-hand side of Eq.~\eqref{eq:mixture_main_alt} has
characteristic function $\exp(-\frac12\xi^{\mathsf T}\mathbf\Omega^{\mathsf T}(\mathbf V+\mathbf C)\mathbf\Omega\xi)=\chi_{\hat\rho_{\mathbf V'}}(\xi)$,
which proves Eq.~\eqref{eq:mixture_main_alt}.

\smsubsection{Proof of Eqs.~\eqref{eq:Ic_thermal}--\eqref{eq:Brec}, the value of the bound}\label{sm:rec_value}
For $\hat\tau_v$ the input covariance matrix is $\mathbf V_{\hat\rho} = v\mathbf I_2$ and by Eqs.~\eqref{eq:XY_rec}--\eqref{eq:XY_env}
the output covariance matrices are $x$--$p$ block diagonal. With $u:=v+\sigma^2$, $w:=v+1/4\sigma^2$, and Eq.~\eqref{eq:constants}, we have
\begin{align}
\mathbf V^B_x&=\begin{pmatrix}u&-\phi_c u\\-\phi_c u&M^2/2+\phi_c^2u\end{pmatrix},& \mathbf V^B_p&={\rm diag}\big(u,\tfrac12\big),\nonumber\\
\mathbf V^E_x&=\begin{pmatrix}\sigma^2&-\sigma^2\\-\sigma^2&w+\sigma^2\end{pmatrix},& \mathbf V^E_p&={\rm diag}\big(w,\sigma^2M^2\big).
\label{eq:thermal_blocks}
\end{align}
By Sec.~\ref{sm:conventions} the symplectic eigenvalues $\pm\nu_k$ are the eigenvalues of $i\mathbf\Omega\mathbf V$. For an $x$--$p$
block-diagonal $\mathbf V=\mathbf V_x\oplus\mathbf V_p$, $(i\mathbf\Omega\mathbf V)^2=-(\mathbf\Omega\mathbf V)^2=\mathbf V_p\mathbf V_x\oplus
\mathbf V_x\mathbf V_p$, so $\nu_+^2$ and $\nu_-^2$ are the two eigenvalues of $\mathbf V_x\mathbf V_p$. Hence
$\nu_+^2\nu_-^2=\det\mathbf V_x\det\mathbf V_p$ and $\nu_+^2+\nu_-^2={\rm tr}\,\mathbf V_x\mathbf V_p$, and since
$(\nu_+\pm\nu_-)^2=(\nu_+^2+\nu_-^2)\pm2\nu_+\nu_-$,
\begin{equation}
\nu_\pm=\tfrac12\big(\sqrt{t+2\sqrt d}\pm\sqrt{t-2\sqrt d}\,\big),
\label{eq:nu_general}
\end{equation}
with $t:={\rm tr}\,\mathbf V_x\mathbf V_p$ and $d:=\det\mathbf V_x\det\mathbf V_p$.
From Eq.~\eqref{eq:thermal_blocks},
\begin{align}
t_B&=u^2+\tfrac12\phi_c^2u+\tfrac14M^2,& d_B&=\tfrac14u^2M^2,\nonumber\\
t_E&=\sigma^2(1+M^2)w+\sigma^4M^2,& d_E&=\sigma^4M^2w^2,
\label{eq:invariants}
\end{align}
so that $t_B\pm2\sqrt{d_B}=A_\pm$ and $t_E\pm2\sqrt{d_E}=B_\pm$ as defined in the main text, and Eq.~\eqref{eq:invariants} reduces to Eq.~\eqref{eq:nu_thermal} of the main text. 
Since $\Ic(\mathcal T_{\phi_c},\hat\tau_v)=S(B)-S(E)$ and both reduced states are Gaussian with covariance matrices
$\mathbf V^B=\mathbf V^B_x\oplus\mathbf V^B_p$ and $\mathbf V^E=\mathbf V^E_x\oplus\mathbf V^E_p$ of Eq.~\eqref{eq:thermal_blocks}, by
Eq.~\eqref{eq:g_sm} $S(B)=\sum_{s=\pm}g(\nu^B_s-\frac12)$ and $S(E)=\sum_{s=\pm}g(\nu^E_s-\frac12)$, which is Eq.~\eqref{eq:Ic_thermal} of the
main text.

\emph{The limit.} As $v\to\infty$, we have both $u\to\infty$ and $w\to\infty$. Expanding the square roots in Eq.~\eqref{eq:nu_general} accordingly, and using $M^2-1=4\sigma^4M^2$,
\begin{align}
\nu^B_+&=u+\frac{\phi_c^2}4-\frac{\phi_c^4}{32u}+O(u^{-2}),\nonumber\\
\nu^B_-&=\frac M2-\frac{\phi_c^2M}{8u}+O(u^{-2}),\nonumber\\
\nu^E_+&=\sigma M\sqrt w+\frac{M}{8\sigma\sqrt w}+O(w^{-3/2}),\nonumber\\
\nu^E_-&=\sigma\sqrt w-\frac1{8\sigma\sqrt w}+O(w^{-3/2}).
\label{eq:nu_asym}
\end{align}
Except $\nu^B_-$, all eigenvalues diverge, and for large $\nu$
\begin{equation}
g(\nu-\tfrac12)=\log_2(e\nu)-\frac1{24\nu^2\ln2}+O(\nu^{-4}).
\label{eq:g_asym}
\end{equation}
Inserting Eqs.~\eqref{eq:nu_asym}--\eqref{eq:g_asym} into Eq.~\eqref{eq:Ic_thermal}, and using the exact product
$\nu^E_+\nu^E_-=\sigma^2Mw$, gives, with $\Ic\equiv\Ic(\mathcal T_{\phi_c},\hat\tau_v)$ and to order $1/v$,
\begin{align}
\Ic\ln2&=\ln\frac{\nu^B_+}{e\,\nu^E_+\nu^E_-}+\frac1{24}\Big[\frac1{(\nu^E_+)^2}+\frac1{(\nu^E_-)^2}\Big]\nonumber\\
&\quad+g\big(\nu^B_--\tfrac12\big)\ln2+O(v^{-2})\nonumber\\
&=\ln\frac{1}{e\sigma^2M}+g\Big(\frac{M-1}2\Big)\ln2-\frac{C(\sigma)\ln2}{v}\nonumber\\
&\quad+O(v^{-2}),
\label{eq:Ic_ratio_sm}
\end{align}
where we used $g'(x)\ln2=\ln\frac{x+1}x$ and 
\begin{align*}
\ln\frac{u+\phi_c^2/4}{w}&=\frac{\sigma^2+\phi_c^2/4-1/4\sigma^2}v+O(v^{-2}),\\
\frac1{24}\Big[\frac1{(\nu^E_+)^2}+\frac1{(\nu^E_-)^2}\Big]&=\frac{1+M^2}{24\sigma^2M^2v}+O(v^{-2}),\\
g\big(\nu^B_--\tfrac12\big)\ln2&=g\big(\tfrac{M-1}2\big)\ln2-\frac{\phi_c^2M}{8v}\ln\frac{M+1}{M-1}\\
&\quad+O(v^{-2}).
\end{align*}
With
$\phi_c^2=8\sigma^6M^2$ and $(1+M^2)/M^2=2-4\sigma^4$, we have
\begin{align}
C(\sigma)\ln2&=\frac1{4\sigma^2}-\sigma^2-2\sigma^6M^2-\frac{1-2\sigma^4}{12\sigma^2}\nonumber\\
&\quad+\sigma^6M^3\ln\frac{M+1}{M-1}.
\label{eq:gap_1v}
\end{align}
The $v^0$ term of Eq.~\eqref{eq:Ic_ratio_sm} is $B_{\rm probe}(\sigma)\ln2$, so $\Ic(\mathcal T_{\phi_c},\hat\tau_v)=B_{\rm probe}(\sigma)-C(\sigma)/v+O(v^{-2})$,
which with $Q(\mathcal T_{\phi_c})=\lim_{v\to\infty}\Ic(\mathcal T_{\phi_c},\hat\tau_v)$, shown in the main text, proves Eq.~\eqref{eq:Brec} in the main text. The coefficient $C(\sigma)$ is positive on $0<\sigma<1/\sqrt2$. Indeed, with $t:=1/M^2=1-4\sigma^4\in(0,1)$, expanding
$\ln\frac{M+1}{M-1}=2\sum_{k\ge0}M^{-(2k+1)}/(2k+1)$ turns the last term of Eq.~\eqref{eq:gap_1v} into
$2\sigma^6M^2+\frac23\sigma^6+2\sigma^6\sum_{k\ge1}t^k/(2k+3)$; the first piece cancels $-2\sigma^6M^2$, and using $\sigma^4=(1-t)/4$ the
remaining terms collect into
\begin{equation}
C(\sigma)\ln2=\frac{t(t+3)}{24\sigma^2}+2\sigma^6\sum_{k\ge1}\frac{t^k}{2k+3}\ >\ 0 .
\label{eq:C_positive}
\end{equation}

\smsubsection{Comparison with the published bounds}\label{sm:rec_prop}
\emph{Near the antidegradability point.} Let $\epsilon:=1/\sqrt2-\sigma>0$. Then $1-4\sigma^4=4\sqrt2\,\epsilon+O(\epsilon^2)$, so
$M=(4\sqrt2\,\epsilon)^{-1/2}\,[1+O(\epsilon)]\to\infty$. Since $(M^2-1)/4=\sigma^4M^2$, one has $B_{\rm probe}=(M/2)\log_2[(M+1)/(M-1)]-\log_2e$ exactly, and expanding for large $M$,
\begin{equation*}
B_{\rm probe}=\frac{4\sqrt2}{3\ln2}\,\epsilon+O(\epsilon^2),\qquad
f_{\rm NAJ}=\frac{4\sqrt2}{\ln2}\,\epsilon+O(\epsilon^2),
\end{equation*}
so $B_{\rm probe}$ vanishes with one third of the slope of the data-processing bound and lies below $f_{\rm NAJ}$ near $1/\sqrt2$.

\emph{Small noise.} As $\sigma\to0$, $M=1+2\sigma^4+O(\sigma^8)$, and $g(x)=x\log_2(e/x)+O(x^2)$ for small $x$. Both bounds
approach the thermal rate $-\log_2(e\sigma^2)$ from above, with
\begin{align*}
B_{\rm probe}+\log_2(e\sigma^2)&=4\sigma^4\log_2\tfrac1\sigma-\tfrac{\sigma^4}{\ln2}+r(\sigma),\nonumber\\
f_{\rm FKG}+\log_2(e\sigma^2)&=2\sigma^4\log_2\tfrac1\sigma+\sigma^4\big(1+\tfrac1{2\ln2}\big)+r(\sigma),
\end{align*}
with remainders $r(\sigma)=O(\sigma^8\log\sigma)$. The gap of $f_{\rm FKG}$ to
the thermal rate is asymptotically half that of $B_{\rm probe}$, so at small noise the flagged bound is the better one.

\smsection{Degradable extensions and antidegradability}\label{sm:zeroset}
The main text argues that an upper bound obtained from a degradable extension can vanish only where the channel it
bounds is itself antidegradable, so that for $\Nsig$ no such bound is zero below $\sigma=1/\sqrt2$. We record the
statement and prove it.
\begin{proposition}\label{prop:zeroset}
Let $\mathcal N$ be a channel and $\mathcal T$ a degradable extension of $\mathcal N$, so that $Q(\mathcal N)\le Q(\mathcal T)$.
If $Q(\mathcal T)=0$, then $\mathcal N$ is antidegradable. In infinite dimension we assume in addition that $\mathcal T$ and
$\mathcal T^{\rm c}$ map thermal inputs to states of finite entropy, as every Gaussian extension does; this is what the proof
needs from Petz's theorem and from the single-letter formula $Q(\mathcal T)=\sup_{\hat\rho}\Ic(\mathcal T,\hat\rho)$
\cite{DevetakShor2005}, both of which are stated in finite dimension.
\end{proposition}
\noindent Hence if a bound $Q(\Nsig)\le Q(\mathcal T)$ of this kind vanished at some $\sigma<1/\sqrt2$, $\Nsig$ would be
antidegradable there, contradicting the fact that $\Nsig$ is antidegradable if and only if $\sigma\ge1/\sqrt2$. See
Eq.~\eqref{eq:zs_exact} below.

The proof of Proposition~\ref{prop:zeroset} uses Lemmas~\ref{lem:closure} and \ref{lem:degzero}, proved in
Secs.~\ref{sm:zs_closure} and \ref{sm:zs_petz}.
\begin{proof}[Proof of Proposition~\ref{prop:zeroset}]
Let $\mathcal T$ be a degradable extension of $\mathcal N$ with $Q(\mathcal T)=0$. Since $\mathcal T$ is degradable,
$Q(\mathcal T)=\sup_{\hat\rho}\Ic(\mathcal T,\hat\rho)$ \cite{DevetakShor2005}, so Lemma~\ref{lem:degzero} makes $\mathcal T$
antidegradable. By definition of an extension, $\mathcal N={\rm Tr}_F\circ\mathcal T$, so Lemma~\ref{lem:closure} with
$\mathcal M={\rm Tr}_F$, $\mathcal V=\mathcal T$ makes $\mathcal N$ antidegradable.
\end{proof}

The rest of this section fixes the definitions and proves the two lemmas.

\smsubsection{Extensions, degradability, antidegradability}\label{sm:zs_defs}
As in the main text, an \emph{extension} of a channel $\mathcal N\colon A\to B$ is a channel
$\mathcal T\colon A\to BF$ with ${\rm Tr}_F\circ\mathcal T=\mathcal N$, so $Q(\mathcal N)\le Q(\mathcal T)$. Write
$\mathcal T^{\rm c}\colon A\to E$ for a complementary channel, which is the map to the environment of a Stinespring
dilation $\hat V\colon A\to BFE$. $\mathcal T$ is \emph{degradable} if $\mathcal G\circ\mathcal T=\mathcal T^{\rm c}$ for
some channel $\mathcal G$, and \emph{antidegradable} if $\mathcal R\circ\mathcal T^{\rm c}=\mathcal T$ for some
channel $\mathcal R$.

\smsubsection{Antidegradability survives composition}\label{sm:zs_closure}
\begin{lemma}[closure]\label{lem:closure}
Let $\mathcal N=\mathcal M\circ\mathcal V$ be a composition of two channels. If $\mathcal V$ is antidegradable, then
$\mathcal N$ is antidegradable for every channel $\mathcal M$; if $\mathcal M$ is antidegradable, then $\mathcal N$ is
antidegradable for every channel $\mathcal V$.
\end{lemma}
\begin{proof}
Let $\hat U\colon A\to BE$ dilate $\mathcal V$ and $\hat W\colon B\to CD$ dilate $\mathcal M$, i.e.,
$$
\mathcal V(\hat\rho) = {\rm Tr}_E(\hat U \hat\rho\hat U^\dagger), \quad \mathcal M(\hat\rho) = {\rm Tr}_D(\hat W \hat\rho\hat W^\dagger).
$$
Write $\hat W':=\hat W\otimes\hat 1_E\colon BE\to CDE$. Then $\hat W'\hat U\colon A\to CDE$ dilates $\mathcal N$, with
environment $DE$ and $\mathcal N^{\rm c}(\hat\rho)={\rm Tr}_C[\hat W'\hat U\hat\rho\hat U^\dagger\hat W'^\dagger]$.

\emph{$\mathcal V$ antidegradable.} This case is Lemma~17 of Ref.~\cite{CubittRuskaiSmith2008}. Since $\hat W'$ is an isometry
acting on the $B$ factor only, ${\rm Tr}_{CD}[\hat W'\hat X\hat W'^\dagger]={\rm Tr}_B[\hat X]$ for every operator $\hat X$ on $BE$. Hence
\begin{equation}
{\rm Tr}_D\circ\mathcal N^{\rm c}(\hat\rho)={\rm Tr}_{CD}[\hat W'\hat U\hat\rho\hat U^\dagger\hat W'^\dagger]={\rm Tr}_B[\hat U\hat\rho\hat U^\dagger]=\mathcal V^{\rm c}(\hat\rho).
\label{eq:closure_trace}
\end{equation}
By assumption there is a channel $\mathcal R$ with $\mathcal R\circ\mathcal V^{\rm c}=\mathcal V$, and then
\begin{equation}
(\mathcal M\circ\mathcal R\circ{\rm Tr}_D)\circ\mathcal N^{\rm c}=\mathcal M\circ\mathcal R\circ\mathcal V^{\rm c}=\mathcal M\circ\mathcal V=\mathcal N ,
\label{eq:closure_post}
\end{equation}
so $\mathcal N$ is antidegradable.

\emph{$\mathcal M$ antidegradable.} Since $\hat W'$ acts on $E$ as the identity, tracing out $E$ instead of $D$ gives
\begin{equation}
{\rm Tr}_E\circ\mathcal N^{\rm c}(\hat\rho)={\rm Tr}_C\big[\hat W\,{\rm Tr}_E[\hat U\hat\rho\hat U^\dagger]\,\hat W^\dagger\big]=\mathcal M^{\rm c}\circ\mathcal V(\hat\rho).
\label{eq:closure_traceE}
\end{equation}
By assumption there is a channel $\mathcal R$ with $\mathcal R\circ\mathcal M^{\rm c}=\mathcal M$, and then
\begin{equation}
(\mathcal R\circ{\rm Tr}_E)\circ\mathcal N^{\rm c}=\mathcal R\circ\mathcal M^{\rm c}\circ\mathcal V=\mathcal N ,
\label{eq:closure_pre}
\end{equation}
so $\mathcal N$ is antidegradable.
\end{proof}

\smsubsection{A degradable channel with zero coherent information is antidegradable}\label{sm:zs_petz}
\noindent The proof of Lemma~\ref{lem:degzero} uses the equality condition in the monotonicity of the relative entropy
$D(\hat\rho\|\hat\sigma):={\rm Tr}[\hat\rho(\log_2\hat\rho-\log_2\hat\sigma)]$ under a channel, due to Petz \cite{Petz1986,Petz1988}. Here we quote the version from \cite{HaydenJozsaPetzWinter2004}.
\begin{lemma}[Petz \cite{Petz1986,Petz1988}; Ref.~\cite{HaydenJozsaPetzWinter2004}, Theorem~3]\label{lem:petz}
Let $\hat\rho$ and $\hat\sigma$ be states and $\mathcal G$ a channel. Then
$D(\mathcal G(\hat\rho)\|\mathcal G(\hat\sigma))\le D(\hat\rho\|\hat\sigma)$, with equality if and only if there exists a channel
$\mathcal R_{\hat\sigma,\mathcal G}$ such that $\mathcal R_{\hat\sigma,\mathcal G}\circ\mathcal G(\hat\rho)=\hat\rho$ and
$\mathcal R_{\hat\sigma,\mathcal G}\circ\mathcal G(\hat\sigma)=\hat\sigma$. Furthermore, on the support of $\mathcal G(\hat\sigma)$,
$\mathcal R_{\hat\sigma,\mathcal G}$ can be given explicitly by
\begin{equation}
\mathcal R_{\hat\sigma,\mathcal G}(\hat X)=\hat\sigma^{1/2}\,\mathcal G^\dagger\big(\mathcal G(\hat\sigma)^{-1/2}\,\hat X\,
\mathcal G(\hat\sigma)^{-1/2}\big)\,\hat\sigma^{1/2},
\label{eq:petz_map}
\end{equation}
where the adjoint map $\mathcal G^\dagger$ is defined as
$$
\mathcal G^\dagger(\hat X)= \sum_i\hat A_i^\dagger \hat X\hat A_i, \text{ if }\mathcal G(\hat X)= \sum_i\hat A_i \hat X\hat A_i^\dagger.
$$
\end{lemma}
\begin{proof}[Proof of Lemma~\ref{lem:petz}]
    See \cite{Petz1986,Petz1988,HaydenJozsaPetzWinter2004}.
\end{proof}

We also need the following property of the recovery map~\eqref{eq:petz_map}.
\begin{lemma}[factorization; cf.\ Ref.~\cite{HaydenJozsaPetzWinter2004}, Eq.~(10)]\label{lem:factorization}
Let $\hat\sigma_R$ be a full-rank state on $R$, $\hat\sigma_B$ a state on $B$, and $\mathcal G$ a channel on $B$. Then
\begin{equation}
\mathcal R_{\hat\sigma_R\otimes\hat\sigma_B,\ {\rm id}_R\otimes\mathcal G}={\rm id}_R\otimes\mathcal R_{\hat\sigma_B,\mathcal G} .
\label{eq:petz_factor}
\end{equation}
\end{lemma}
\begin{proof}[Proof of Lemma~\ref{lem:factorization}]
Since $({\rm id}_R\otimes\mathcal G)(\hat\sigma_R\otimes\hat\sigma_B)=\hat\sigma_R\otimes\mathcal G(\hat\sigma_B)$
and $({\rm id}_R\otimes\mathcal G)^\dagger={\rm id}_R\otimes\mathcal G^\dagger$, Eq.~\eqref{eq:petz_map} gives, on a product operator,
\begin{align*}
&\mathcal R_{\hat\sigma_R\otimes\hat\sigma_B,\,{\rm id}_R\otimes\mathcal G}(\hat X_R\otimes\hat X_B)\nonumber\\
&\quad=\hat\sigma_R^{1/2}\hat\sigma_R^{-1/2}\hat X_R\hat\sigma_R^{-1/2}\hat\sigma_R^{1/2}\nonumber\\
&\qquad\otimes\hat\sigma_B^{1/2}\,\mathcal G^\dagger\big(\mathcal G(\hat\sigma_B)^{-1/2}\hat X_B\,\mathcal G(\hat\sigma_B)^{-1/2}\big)\hat\sigma_B^{1/2}\nonumber\\
&\quad=\hat X_R\otimes\mathcal R_{\hat\sigma_B,\mathcal G}(\hat X_B),
\end{align*}
where $\hat\sigma_R^{1/2}\hat\sigma_R^{-1/2}=\hat 1_R$ because $\hat\sigma_R$ is full rank. By linearity, Eq.~\eqref{eq:petz_factor} follows.
\end{proof}

\begin{lemma}\label{lem:degzero}
Let $\mathcal T$ be degradable with $\sup_{\hat\rho}\Ic(\mathcal T,\hat\rho)=0$. Then $\mathcal T$ is
antidegradable.
\end{lemma}
\begin{proof}
Let $\mathcal G$ degrade $\mathcal T$, so $\mathcal G\circ\mathcal T=\mathcal T^{\rm c}$, and let $\hat V\colon A\to BE$ be the Stinespring
dilation that defines $\mathcal T^{\rm c}$. Fix a full-rank input $\hat\rho'=\sum_i\lambda_i|i\rangle\langle i|$, all $\lambda_i>0$, with
purification $|\Phi\rangle_{RA}=\sum_i\sqrt{\lambda_i}\,|i\rangle_R|i\rangle_A$, whose $R$-marginal ${\rm Tr}_A|\Phi\rangle\langle\Phi|=\sum_i\lambda_i|i\rangle\langle i|_R$
is full rank as well. Write $\hat\tau:=\mathcal T(\hat\rho')$ and put
\begin{align*}
\hat\omega_{RB}&:=({\rm id}_R\otimes\mathcal T)(|\Phi\rangle\langle\Phi|),\\
\hat\omega_{RE}&:=({\rm id}_R\otimes\mathcal T^{\rm c})(|\Phi\rangle\langle\Phi|)=({\rm id}_R\otimes\mathcal G)(\hat\omega_{RB}),\\
\hat\omega_B&={\rm Tr}_R\hat\omega_{RB}=\mathcal T({\rm Tr}_R|\Phi\rangle\langle\Phi|)=\mathcal T(\hat\rho')=\hat\tau,\\
\hat\omega_E&={\rm Tr}_R\hat\omega_{RE}=\mathcal G({\rm Tr}_R\hat\omega_{RB})=\mathcal G(\hat\tau).
\end{align*}
The first two are marginals of the pure state $(\hat 1_R\otimes\hat V)|\Phi\rangle$ on $RBE$ and we write $S(RB):=S(\hat\omega_{RB})$, $S(B):=S(\hat\omega_B)$ for its marginals. Let
\begin{equation*}
I(R{:}B):=S(R)+S(B)-S(RB)=D(\hat\omega_{RB}\|\hat\omega_R\otimes\hat\omega_B)
\end{equation*}
be the mutual information of $\hat\omega_{RB}$, and likewise $I(R{:}E)$ that of $\hat\omega_{RE}$. Then by the monotonicity of relative entropy, we have 
$$
I(R{:}B) \ge I(R{:}E) = D\big(({\rm id}_R\otimes\mathcal G)(\hat\omega_{RB})\,\big\|\,({\rm id}_R\otimes\mathcal G)(\hat\omega_R\otimes\hat\tau)\big),
$$
where we used $\hat\omega_R\otimes\hat\omega_E=({\rm id}_R\otimes\mathcal G)(\hat\omega_R\otimes\hat\tau)$.
Purity of the state on $RBE$ gives
$S(RB)=S(E)$ and $S(RE)=S(B)$, and therefore
\begin{align}
I(R{:}B)-I(R{:}E)&=[S(R)+S(B)-S(RB)]\nonumber\\
&\quad-[S(R)+S(E)-S(RE)]\nonumber\\
&=2\,[S(B)-S(E)]=2\,\Ic(\mathcal T,\hat\rho') \ge 0.
\label{eq:IRB_IRE}
\end{align}
Hence $\Ic(\mathcal T,\hat\rho')=0$ by the hypothesis on $\mathcal T$, and equality holds in Lemma~\ref{lem:petz} with recovery map
$\mathcal R_{\hat\omega_R\otimes\hat\tau,\,{\rm id}_R\otimes\mathcal G}$. Since $\hat\omega_R={\rm Tr}_B\hat\omega_{RB}={\rm Tr}_A|\Phi\rangle\langle\Phi|$ is full rank, as $\mathcal T$ is trace preserving, Lemma~\ref{lem:factorization} implies the recovery map factorizes as ${\rm id}_R\otimes\mathcal R$ with
$\mathcal R:=\mathcal R_{\hat\tau,\mathcal G}$, a channel $E\to B$. Furthermore, by Lemma~\ref{lem:petz},
$$
\hat\omega_{RB} = ({\rm id}_R\otimes\mathcal R)\circ ({\rm id}_R\otimes\mathcal G)(\hat\omega_{RB}) = ({\rm id}_R\otimes\mathcal R)(\hat\omega_{RE}),
$$
or
$$
({\rm id}_R\otimes\mathcal T)(|\Phi\rangle\langle\Phi|) = ({\rm id}_R\otimes\mathcal R\circ\mathcal T^{\rm c})(|\Phi\rangle\langle\Phi|).
$$
Since all $\lambda_i>0$,
$({\rm id}_R\otimes\mathcal M)(|\Phi\rangle\langle\Phi|)=\sum_{ij}\sqrt{\lambda_i\lambda_j}\,|i\rangle\langle j|\otimes\mathcal M(|i\rangle\langle j|)$
determines a linear map $\mathcal M$ completely. Hence the last identity gives $\mathcal R\circ\mathcal T^{\rm c}=\mathcal T$ implying that $\mathcal T$ is
antidegradable.
\end{proof}
\noindent\emph{The infinite-dimensional case.} Lemma~\ref{lem:petz} is quoted from Ref.~\cite{HaydenJozsaPetzWinter2004}, which works
in finite dimension. The theorem itself is due to Petz and holds in infinite dimension whenever the relative entropies involved are
finite \cite{Petz1986,Petz1988}. Since the recovery map is defined there through the relative modular operator and coincides with
Eq.~\eqref{eq:petz_map}, the computation of Lemma~\ref{lem:factorization} carries over. For a bosonic $\mathcal T$ we take $\hat\rho'$
thermal and use the hypothesis of Proposition~\ref{prop:zeroset} that $\mathcal T$ and $\mathcal T^{\rm c}$ map it to states of
finite entropy, which holds for every Gaussian $\mathcal T$ and in particular for $\mathcal T_\phi$; then $I(R{:}B)$ and $I(R{:}E)$ are finite relative entropies
and Petz's theorem applies. The last step of the proof determines $\mathcal M$ on every Fock matrix unit $|i\rangle\langle j|$, and
hence on every input.

\smsubsection{Antidegradability of $\Nsig$}\label{sm:zs_proof}

\begin{lemma}[Lami, Khatri, Adesso and Wilde \cite{LamiKhatriAdessoWilde2019}]\label{lem:lkaw}
Let $k\ge2$. There is a channel from $A$ to $k$ receivers whose reduced channel to each receiver is $\Nsig$ if and only if
$\sigma^2\ge1-1/k$. In particular, a channel from $A$ to two receivers whose reduced channel to each receiver is $\Nsig$ exists if and
only if $\sigma^2\ge1/2$.
\end{lemma}
\begin{proof}[Proof of Lemma~\ref{lem:lkaw}]
    See \cite{LamiKhatriAdessoWilde2019}.
\end{proof}
\begin{lemma}\label{lem:zs_exact}
    \begin{equation}
    \Nsig\ \text{is antidegradable}\iff\sigma\ge1/\sqrt2 .
    \label{eq:zs_exact}
    \end{equation}
\end{lemma}
\begin{proof}[Proof of Lemma~\ref{lem:zs_exact}]
($\Leftarrow$) Let $\Phi_{\eta,0}$ be the pure-loss channel, the thermal attenuator of Eq.~\eqref{eq:XY_sm} with $\nu=0$. It is
antidegradable iff $\eta\le1/2$ \cite{CarusoGiovannetti2006,WolfPerezGarciaGiedke2007}, and composing the pairs
$(\mathbf X,\mathbf Y)$ of Eq.~\eqref{eq:XY_sm} gives
$\Nsig=\Phi_{1-\sigma^2,0}\circ\mathcal A_{1/(1-\sigma^2)}$ \cite{NohAlbertJiang2019}, so Lemma~\ref{lem:closure} with
$\mathcal M=\Phi_{1-\sigma^2,0}$, $\mathcal V=\mathcal A_{1/(1-\sigma^2)}$ makes $\Nsig$ antidegradable for $\sigma^2\ge1/2$.

($\Rightarrow$) Let $\mathcal N\colon A\to B$ be antidegradable, with $\mathcal R\circ\mathcal N^{\rm c}=\mathcal N$ and
$\hat V\colon A\to BE$ a Stinespring dilation of $\mathcal N$, and put
\begin{equation}
\widetilde{\mathcal M}(\hat\rho):=({\rm id}_B\otimes\mathcal R)\big[\hat V\hat\rho\hat V^\dagger\big],
\label{eq:twoext_from_adeg}
\end{equation}
whose outputs are $B$ and the output system $B_2$ of $\mathcal R$, which is of the same kind as $B$ because
$\mathcal R\circ\mathcal N^{\rm c}=\mathcal N$ maps into $B$. Its marginals are
${\rm Tr}_{B_2}\circ\widetilde{\mathcal M}={\rm Tr}_E[\hat V\,\cdot\,\hat V^\dagger]=\mathcal N$, because $\mathcal R$ is trace
preserving, and ${\rm Tr}_B\circ\widetilde{\mathcal M}=\mathcal R\circ\mathcal N^{\rm c}=\mathcal N$. So an antidegradable channel
admits a two-receiver channel of the kind in Lemma~\ref{lem:lkaw}. For $\mathcal N=\Nsig$, Lemma~\ref{lem:lkaw} with $k=2$ gives
$\sigma^2\ge1/2$.

\end{proof}

\end{document}